\documentclass[a4paper,11pt]{article}
\usepackage{jheppub} 
\usepackage{graphicx,tikz}
\usetikzlibrary{arrows.meta,decorations.pathmorphing}

\makeatletter
\newcommand{\hybridcgcfigurepanel}[1]{%
  \vbox{\offinterlineskip
    \hbox{\begingroup
      \advance\c@figure\@ne
      \let\HyperRaiseLinkDefault\z@
      \phantomsection
      \protected@edef\@currentlabel{\thefigure.#1}%
      \label{fig:hybrid-cgc-amplitudes-#1}%
    \endgroup}%
    \hbox{\includegraphics{fig/hybrid-cgc-amplitudes-#1.pdf}}%
  }%
}
\makeatother

\title{\boldmath Matching next-to-leading-order Color Glass Condensate to parton showers in forward $pA$ collisions}

\author[a]{Si-Wei Dai}
\author[a]{Haowu Duan}
\author[a]{Qi Wang}
\author[b]{Shu-Yi Wei}
\author[a]{Cong Yi}
\author[a]{Wenbin Zhao}
\emailAdd{WenbinZhao@ccnu.edu.cn}
\affiliation[a]{Key Laboratory of Quark and Lepton Physics (MOE) \& Institute of Particle Physics, Central China Normal University, Wuhan 430079, China}
\affiliation[b]{Institute of Frontier and Interdisciplinary Science, Key Laboratory of Particle Physics and Particle Irradiation (MOE), Shandong University, Qingdao, Shandong 266237, China}

\abstract{We take a first step toward a next-to-leading-order (NLO) event generator for forward particle production in proton--nucleus collisions within the hybrid Color Glass Condensate framework. In the projectile-quark channel, comprising the Born and virtual contributions and the real $q\to qg$ emission, we subtract the final-state collinear and double-parton-scattering singularities locally and absorb the rapidity logarithm into Balitsky--Kovchegov evolution. The one- and two-parton final-state contributions are separately finite. The resolved quark--gluon state is evaluated at the target momentum fraction it actually probes, and finite compensation terms ensure that the weights reproduce the NLO single-inclusive cross section. These weights are matched to the space-like and time-like showers of \textsc{Pythia}~8 in the spirit of the MC@NLO method, so that the fixed-order NLO result is recovered at $\mathcal{O}(\alpha_s)$ without double counting. Radiation from the target side is generated by a backward parton-branching shower built on the dipole gluon distribution, and hadronization is performed with the Lund string model. A single event sample thus provides single-inclusive hadron spectra at NLO plus parton-shower accuracy, together with dihadron correlations at leading order with parton-shower corrections for all azimuthal separations, including the pedestal from double-parton scattering. The large logarithms that can drive fixed-order NLO results negative are resummed by the shower, and the matched single-inclusive spectrum remains positive over the full transverse-momentum range considered. In a first application at $\sqrt{s_{NN}}=5.36$~TeV, we find a suppression of the away-side dihadron peak from proton to lead targets, comparable to that of an improved-TMD calculation with Sudakov resummation in the same channel.}

\begin{document}

\maketitle
\flushbottom

\section{Introduction}
\label{sec:intro}
At high energies, the gluon density of a hadron grows rapidly toward small momentum fraction $x$. Once gluon occupation numbers reach order $1/\alpha_s$, recombination and multiple scattering compete with gluon splitting and the system enters the saturation regime~\cite{Gribov:1983ivg,Mueller:1985wy}, characterized by the saturation momentum $Q_s(x)$, which grows with energy and, for a nucleus, as $Q_s^2\propto A^{1/3}$~\cite{McLerran:1993ni,McLerran:1993ka,McLerran:1994vd}. The Color Glass Condensate (CGC) is the effective theory of QCD in this regime~\cite{McLerran:1993ni,McLerran:1993ka,Gelis:2010nm,Kovchegov:2012mbw,Morreale:2021pnn,Iancu:2026jlb}. In CGC, the scattering of a dilute projectile off a dense target is described by correlators of light-like Wilson lines, whose $x$ evolution is governed by the Balitsky--Kovchegov (BK)~\cite{Balitsky:1995ub,Kovchegov:1999yj} and JIMWLK~\cite{Jalilian-Marian:1997qno,Jalilian-Marian:1997jhx,Kovner:1999bj,Kovner:2000pt,Weigert:2000gi,Iancu:2000hn,Iancu:2001ad,Ferreiro:2001qy,McLerran:2002wj,Iancu:2003xm,Weigert:2005us} equations. Forward particle production in proton--nucleus ($pA$) collisions is particularly well suited to probe this physics. In the hybrid formalism~\cite{Dumitru:2002qt,Dumitru:2005gt}, a large-$x$ parton from the proton, described by collinear parton distributions, scatters off the small-$x$ gluon field of the nucleus.

In hadronic collisions, two classes of forward observables have been the main probes of saturation. The first is the nuclear modification factor $R_{pA}$ of single inclusive hadrons and jets~\cite{Zheng:2014vka,Bergabo:2022tcu,Iancu:2022gpw,Caucal:2025zkl,Stasto:2018rci,Caucal:2026yzl}. At RHIC, forward hadron yields in $d$+Au collisions are suppressed relative to scaled $pp$ yields, increasingly so at larger rapidity~\cite{BRAHMS:2004xry,STAR:2006dgg}. At the LHC, ALICE and LHCb have measured $R_{p\mathrm{Pb}}$~\cite{ALICE:2012mj,LHCb:2021vww}, with the forward LHCb data reaching $x\sim10^{-5}$--$10^{-6}$. The second class is the azimuthal correlation of forward dihadrons and dijets~\cite{Marquet:2007vb,Dominguez:2010xd,Mueller:2013wwa,Zheng:2014vka,Stasto:2018rci,Mantysaari:2019hkq,Bergabo:2022tcu,Iancu:2022gpw,vanHameren:2023oiq,Caucal:2025zkl,Duan:2026jrk,Salazar:2026bmt}. Multiple scattering off the target generates a transverse momentum imbalance of order $Q_s$, which broadens and suppresses the away-side peak in $pA$ relative to $pp$ collisions~\cite{Marquet:2007vb,Albacete:2010pg,Dominguez:2011wm,Stasto:2011ru,Lappi:2012nh}. This suppression was observed in forward $d$+Au collisions by STAR~\cite{Braidot:2010ig} and PHENIX~\cite{PHENIX:2011puq}, and later in forward di-$\pi^0$ correlations in $p$+$p$, $p$+Al and $p$+Au collisions by STAR~\cite{STAR:2021fgw}. ATLAS has measured forward dijet correlations in $p$+Pb collisions~\cite{ATLAS:2019jgo}, and the ALICE FoCal upgrade will extend such measurements to considerably smaller $x$~\cite{Al-Mashad:2022zbq}. In addition, at the future EIC and EicC~\cite{Accardi:2012qut,AbdulKhalek:2021gbh,Xiao:2026tbs}, dihadron correlations in $eA$ collisions will provide a cleaner probe.

In hadronic collisions, the dihadron correlation function also contains a sizable $\Delta\phi$-independent pedestal, which is much smaller in DIS~\cite{Zheng:2014vka,Duan:2026jrk}. In forward kinematics, a large part of this pedestal is expected to arise from double-parton scattering (DPS), where two partons of the projectile scatter independently off the target~\cite{Strikman:2001gz,Strikman:2010bg,Lappi:2012nh,dEnterria:2012jam,Blok:2019fgg,Helenius:2019uge}. Since the pedestal affects the normalization of the correlation function and the extraction of the away-side yield, its size and origin bear directly on the interpretation of the saturation signal.

A quantitative test of saturation also requires calculations beyond leading order (LO). The next-to-leading-order (NLO) cross section for forward single inclusive hadron production in $pA$ collisions was derived in the hybrid formalism in Refs.~\cite{Chirilli:2011km,Chirilli:2012jd}, with collinear divergences absorbed into the parton distribution and fragmentation functions and the rapidity divergence into the BK evolution of the target. Its first numerical evaluation gave negative cross sections at moderately large transverse momentum~\cite{Stasto:2013cha}, a problem since addressed by modified rapidity subtractions~\cite{Kang:2014lha,Altinoluk:2014eka,Ducloue:2016shw,Iancu:2016vyg,Ducloue:2017mpb}, the exact kinematical constraint~\cite{Watanabe:2015tja}, threshold resummation~\cite{Liu:2020mpy,Shi:2021hwx,Wang:2022zdu}, and a complete NLO calculation of forward $\pi^0$ production~\cite{Mantysaari:2023vfh}. In DIS, NLO small-$x$ evolution~\cite{Balitsky:2007feb} and NLO impact factors for inclusive, dijet and dihadron production~\cite{Beuf:2017bpd,Hanninen:2017ddy,Caucal:2021ent,Taels:2022tza,Bergabo:2022tcu,Caucal:2023fsf,Radhakrishnan:2026bxy,Cao:2026zwo,Pan:2026ftz} are available, while NLO corrections to forward dijet production in $pA$ collisions are being worked out~\cite{Iancu:2018hwa,Iancu:2020mos,Caucal:2026ymj}. For back-to-back correlations, fixed-order accuracy is insufficient: when the relative transverse momentum $P$ of the two partons is much larger than the imbalance $q$, soft and collinear radiation generates Sudakov double logarithms $\alpha_s\ln^2(P^2/q^2)$~\cite{Mueller:2012uf,Mueller:2013wwa}. These logarithms broaden the correlation already in $pp$ collisions and compete with saturation-induced broadening in $pA$ collisions, so they must be resummed, or generated by a parton shower, before the $pp$ baseline can be described and the saturation effect isolated.

Monte Carlo event generators naturally combine these ingredients: they include multiple emissions, hadronization and decays, produce complete final states, and allow experimental kinematic cuts to be applied event by event. Existing small-$x$ generators include LO CGC dijet samplers interfaced with \textsc{Pythia}~\cite{Dumitru:2018kuw}, generators based on improved TMD factorization with parton showers~\cite{vanHameren:2016kkz,CASCADE:2021bxe,Kotko:2026uhl}, parton-branching algorithms with gluon recombination~\cite{Shi:2022hee,Shi:2023ejp,Ke:2026ytl}, an LO CGC event generator for forward hadron production in $pp$ collisions~\cite{Fujii:2026ccu}, and, for DIS, our recent generator CGC-py~\cite{Duan:2026jrk}. All of them, however, rely on LO hard matrix elements. In collinear factorization, NLO matching to parton showers is well established through the MC@NLO~\cite{Frixione:2002ik} and POWHEG~\cite{Nason:2004rx,Frixione:2007vw} methods and has been automated~\cite{Alwall:2014hca}. To our knowledge, no such matching has yet been performed in the CGC framework.

In this work, we take an important first step toward an NLO event generator for forward particle production in $pA$ collisions within the CGC hybrid framework. As a first step, we restrict the hard process to the quark channel: the $q\to q$ Born and virtual contributions and the $q\to qg$ real emission. The collinear, rapidity and DPS subtractions are organized such that the NLO result is expressed as separately finite contributions with one- and two-parton final states. The resolved $qg$ state is evaluated at its exact target momentum fraction, and finite compensation terms ensure that the projected weights reproduce the NLO single inclusive spectra of Refs.~\cite{Chirilli:2011km,Chirilli:2012jd}. These contributions are matched to the space-like and time-like showers of \textsc{Pythia}~8.3~\cite{Bierlich:2022pfr} in the spirit of the MC@NLO prescription. Radiation on the target side is generated by a backward parton-branching shower~\cite{CASCADE:2021bxe} built on the dipole gluon distribution~\cite{Dominguez:2011wm}, and hadronization is performed with the Lund string model. A single event sample thus yields single inclusive hadron spectra at NLO+Parton-Shower (PS) accuracy together with dihadron correlations at LO+PS accuracy that include shower effects beyond the back-to-back correlation limit. Both observables can therefore be studied simultaneously. We also use the generator to examine, at a qualitative level, the pedestal in forward dihadron correlations in $pp$ and $pA$ collisions.

The paper is organized as follows. Section~\ref{sec:hybrid-cgc} presents the NLO calculation in the hybrid formalism and the construction of the finite one- and two-parton contributions. Section~\ref{sec:nlo-shower-matching} describes the matching to the parton shower, the target-side small-$x$ branching and hadronization. Numerical results are presented in section~\ref{sec:numerical_results}, and conclusions are given in section~\ref{sec:conclusion}.

\section{Forward parton production at NLO in the hybrid CGC formalism}
\label{sec:hybrid-cgc}
We consider forward particle production in proton--proton and proton--nucleus collisions, restricting the hard process to the projectile-quark channel. Up to next-to-leading order, the partonic processes are
\begin{equation}
  \begin{split}
  q + A &\to q + \mathcal{X},
  \end{split}
  \label{eq:born-process}
\end{equation}
\begin{equation}
  \begin{split}
  q + A &\to q + g + \mathcal{X},
  \end{split}
  \label{eq:real-process}
\end{equation}
where $A$ is the target proton or nucleus and $\mathcal{X}$ the unobserved target remnant. Process~\eqref{eq:born-process} gives the leading-order (Born) contribution and its virtual correction, and process~\eqref{eq:real-process} the real-emission correction, in which either the quark or the gluon can be the observed parton. Together they make up the NLO single-inclusive cross section in the quark channel.

In the dilute--dense hybrid CGC formalism~\cite{Dumitru:2005gt,Chirilli:2012jd}, the large-$x$ projectile quark is described by a collinear parton distribution, and its multiple scattering off the small-$x$ target by correlators of eikonal Wilson lines. The NLO single-inclusive cross section in this formalism has been derived in Refs.~\cite{Chirilli:2011km,Chirilli:2012jd}. We derive the Born, real-emission, and virtual contributions in Sec.~\ref{subsec:born-real} and construct subtraction terms for the final-state collinear and DPS singularities in Sec.~\ref{subsec:subtractions}. In Sec.~\ref{subsec:nlo-single-inclusive}, we combine the one-parton terms with the two-parton contribution integrated over the unobserved parton. Collinear factorization and rapidity subtraction give the NLO single-inclusive quark and gluon spectra. In Sec.~\ref{subsec:finite-hard-weights}, we evaluate the differential quark--gluon cross section at the target momentum fraction $x_A$ set by both outgoing partons. We obtain the one-parton contribution by subtracting the integrated pair contribution from the NLO single-inclusive spectra. These one-parton and pair yields enter the matching to the parton shower in Sec.~\ref{sec:nlo-shower-matching}. We begin with the kinematics and the target correlators.

\subsection{Kinematics and target correlators}
\label{subsec:kinematics-correlators}
We take the projectile to move in the $+z$ direction and use the light-cone convention $p^\pm=E\pm p_z$, so that a massless parton with transverse momentum $p_T$ and rapidity $y$ has $p^\pm=p_T e^{\pm y}$. For a single observed massless parton, we define
\begin{equation}
  \begin{split}
  &x_B=\frac{p_T e^{y}}{\sqrt{s}},
  \qquad
  x_g=\frac{p_T e^{-y}}{\sqrt{s}}.
  \end{split}
  \label{eq:one-body-fractions}
\end{equation}
At Born level, $x_B$ is the momentum fraction of the incoming projectile quark and $x_g$ is the momentum fraction transferred from the small-$x$ target; note that $x_Bx_gs=p_T^2$.

For the two-parton final state, we denote the momenta of the outgoing quark and gluon by $p_1$ and $p_2$, their transverse momenta by $\mathbf{p}_1$ and $\mathbf{p}_2$, and write $p_{iT}=|\mathbf{p}_i|$. Plus- and minus-momentum conservation give the projectile and target momentum fractions, respectively,
\begin{equation}
  \begin{split}
  &x_p=\frac{p_{1T}e^{y_1}+p_{2T}e^{y_2}}{\sqrt{s}},
  \qquad
  x_A=\frac{p_{1T}e^{-y_1}+p_{2T}e^{-y_2}}{\sqrt{s}}.
  \end{split}
  \label{eq:two-body-fractions}
\end{equation}
The splitting fraction
\begin{equation}
  \begin{split}
  &z=\frac{p_1^+}{p_1^++p_2^+}
  \end{split}
  \label{eq:splitting-fraction}
\end{equation}
is the fraction of the parent-quark plus momentum carried by the outgoing quark, and $1-z$ carried by the gluon. The total and relative transverse momenta of the pair are
\begin{equation}
  \begin{split}
  &\mathbf q=\mathbf{p}_1+\mathbf{p}_2,
  \qquad
  \mathbf{P}=(1-z)\mathbf{p}_1-z\mathbf{p}_2,
  \end{split}
  \label{eq:total-relative-momenta}
\end{equation}
with $q=|\mathbf q|$ and $P=|\mathbf{P}|$. In terms of these variables, the invariant mass of the $qg$ pair and the product of the longitudinal fractions are
\begin{equation}
  \begin{split}
  &M_{qg}^2=(p_1+p_2)^2=\frac{P^2}{z(1-z)},
  \qquad
  x_p x_A s=q^2+M_{qg}^2.
  \end{split}
  \label{eq:qg-invariants}
\end{equation}

The interaction with the target is described by fundamental and adjoint Wilson lines, $V(\mathbf{x})$ and $U(\mathbf{x})$. For a lightlike vector $n^\mu$ along the projectile trajectory, the fundamental Wilson line is
\begin{equation}
  \begin{split}
  &V(\mathbf{x})=\mathcal{P}\exp\left[ig\int_{-\infty}^{\infty}\mathrm{d}\lambda\,n^\mu A_\mu^a(\lambda n+\mathbf x)\,t^a\right],
  \end{split}
  \label{eq:fundamental-wilson-line}
\end{equation}
where $\mathbf x$ is the transverse position and $\mathcal{P}$ denotes path ordering along the trajectory. With the fundamental generators normalized as $\mathrm{tr}(t^at^b)=\delta^{ab}/2$, the adjoint Wilson line is
\begin{equation}
  \begin{split}
  &U^{ab}(\mathbf{x})=2\,\mathrm{tr}\left[t^aV(\mathbf{x})t^bV^\dagger(\mathbf{x})\right].
  \end{split}
  \label{eq:adjoint-wilson-line}
\end{equation}

We denote the target average at momentum fraction $X$ by $\langle\cdots\rangle_X$. Neglecting the impact-parameter dependence and assuming rotational symmetry, the dipole correlators depend only on $r=|\mathbf{x}-\mathbf{y}|$:
\begin{equation}
  \begin{split}
  S_F(r,X)&=\frac{1}{N_c}\left\langle\mathrm{tr}\left[V(\mathbf{x})V^\dagger(\mathbf{y})\right]\right\rangle_X,
  \end{split}
  \label{eq:fundamental-dipole}
\end{equation}
\begin{equation}
  \begin{split}
  S_A(r,X)&=\frac{1}{N_c^2-1}\left\langle\mathrm{tr}\left[U(\mathbf{x})U^\dagger(\mathbf{y})\right]\right\rangle_X.
  \end{split}
  \label{eq:adjoint-dipole}
\end{equation}
We use the Fourier conventions
\begin{equation}
  \begin{split}
  \widetilde{S}_R(\mathbf{k},X)&=\int\frac{\mathrm{d}^2\mathbf{r}}{(2\pi)^2}\,e^{-i\mathbf{k}\cdot\mathbf{r}}S_R(\mathbf{r},X),
  \end{split}
  \label{eq:dipole-fourier-transform}
\end{equation}
\begin{equation}
  \begin{split}
  S_R(\mathbf{r},X)&=\int\mathrm{d}^2\mathbf{k}\,e^{i\mathbf{k}\cdot\mathbf{r}}\,\widetilde{S}_R(\mathbf{k},X),
  \qquad R=F,A.
  \end{split}
  \label{eq:dipole-inverse-transform}
\end{equation}

The integral over the overall transverse position gives the effective target area $S_{\perp}$. Following Ref.~\cite{Lappi:2012nh}, we divide the cross
sections by this area to obtain differential yields
\begin{equation}
  \begin{split}
  &\mathrm dN\equiv\frac{\mathrm d\sigma}{S_\perp}.
  \end{split}
  \label{eq:yield-normalization}
\end{equation}

\subsection{Born, real, and virtual contributions}
\label{subsec:born-real}
The leading order amplitude in Figure~\ref{fig:hybrid-cgc-amplitudes-a} gives the yield~\cite{Chirilli:2012jd}
\begin{equation}
  \begin{split}
  &\frac{\mathrm dN_{\rm LO}^{q}}
    {\mathrm dy\,\mathrm d^2\mathbf p}
    =x_B f_q(x_B,\mu^2)\,\widetilde{S}_F(\mathbf{p},x_g),
  \end{split}
  \label{eq:born-hard-density}
\end{equation}
where $f_q$ is the collinear quark distribution of the projectile and $\mu$ is the scale. 

\begin{figure}[t]
    \centering
    \resizebox{\textwidth}{!}{%
        \vbox{\offinterlineskip
            \hbox{\hybridcgcfigurepanel{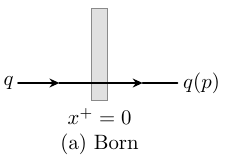}\hybridcgcfigurepanel{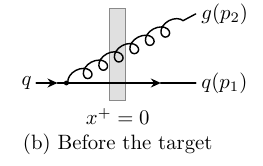}\hybridcgcfigurepanel{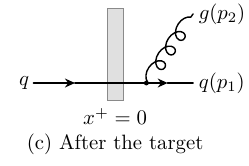}}%
            \hbox{\hybridcgcfigurepanel{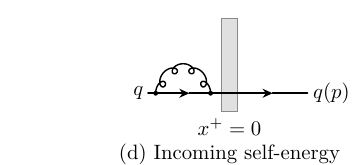}\hybridcgcfigurepanel{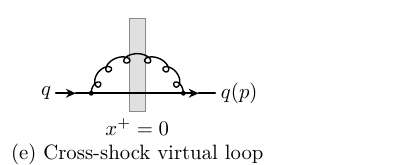}}%
        }%
    }
    \caption{Scattering of a projectile quark off the target shock wave at $x^+=0$, with light-cone time $x^+$ running from left to right; bold symbols denote transverse positions. (a)~Leading-order eikonal scattering, in which the quark acquires a fundamental Wilson line $V(\mathbf{b})$. (b,c)~The two light-cone time orderings of real $q\to qg$ emission. In~(b), the gluon is emitted before the target ($x^+<0$), and both daughters cross the shock wave, the quark acquiring $V(\mathbf{b})$ and the gluon an adjoint Wilson line $U(\mathbf{x})$. In~(c), the parent quark crosses the target, acquiring $V(\mathbf{v})$, and emits the gluon afterward ($x^+>0$). (d,e)~Representative one-loop amplitudes that interfere with the Born amplitude; the gluon is emitted before the shock wave and reabsorbed either before it~(d) or after it~(e).}
    \label{fig:hybrid-cgc-amplitudes}
\end{figure}

For real emission, the outgoing quark and gluon carry $p_1^+=zp^+$ and $p_2^+=(1-z)p^+$ and sit at transverse positions $\mathbf{b}$ and $\mathbf{x}$, respectively; primed coordinates refer to the conjugate amplitude. The transverse position of the parent quark is
\begin{equation}
  \begin{split}
  &\mathbf{v}=z\mathbf{b}+(1-z)\mathbf{x},\qquad \mathbf{v}'=z\mathbf{b}'+(1-z)\mathbf{x}'.
  \end{split}
  \label{eq:real-parent-coordinates}
\end{equation}
Figures~\ref{fig:hybrid-cgc-amplitudes-b} and~\ref{fig:hybrid-cgc-amplitudes-c} show the two time orderings of real emission. If the quark splits before the target, the daughters acquire $V(\mathbf{b})$ and $U(\mathbf{x})$; if it splits after the target, the parent quark acquires $V(\mathbf{v})$. The two orderings enter the amplitude with opposite signs, and squaring them gives~\cite{Marquet:2007vb,Lappi:2012nh,Chirilli:2012jd}
\begin{equation}
  \begin{split}
  \frac{\mathrm{d}\sigma^{qA\to qg\mathcal{X}}}{\mathrm{d}p_1^+\,\mathrm{d}^2\mathbf{p}_1\,\mathrm{d}p_2^+\,\mathrm{d}^2\mathbf{p}_2}
  ={}&\alpha_s(\mu^2)C_F\,\delta(p^+-p_1^+-p_2^+)\int\frac{\mathrm{d}^2\mathbf{b}\,\mathrm{d}^2\mathbf{x}\,\mathrm{d}^2\mathbf{b}'\,\mathrm{d}^2\mathbf{x}'}{(2\pi)^8}\,e^{-i\mathbf{p}_1\cdot(\mathbf{b}-\mathbf{b}')-i\mathbf{p}_2\cdot(\mathbf{x}-\mathbf{x}')}\\
  &\times\sum_{\alpha,\beta,\lambda}\phi_{\alpha\beta}^{\lambda*}(\mathbf{b}'-\mathbf{x}')\,\phi_{\alpha\beta}^{\lambda}(\mathbf{b}-\mathbf{x})\\
  &\times\Bigl[S^{(4)}(\mathbf{b},\mathbf{x};\mathbf{b}',\mathbf{x}')-S^{(3)}(\mathbf{b},\mathbf{x};\mathbf{v}')-S^{(3)*}(\mathbf{b}',\mathbf{x}';\mathbf{v})+S^{(2)}(\mathbf{v},\mathbf{v}')\Bigr],
  \end{split}
  \label{eq:partonic-real-cross-section}
\end{equation}
where $C_F=(N_c^2-1)/(2N_c)$, $\phi_{\alpha\beta}^{\lambda}$ the light-cone wave function for $q\to qg$, $\alpha$ and $\beta$ the quark helicities, and $\lambda$ is the gluon polarization. The Wilson line correlators are defined below,
\begin{equation}
  \begin{split}
  S^{(4)}(\mathbf{b},\mathbf{x};\mathbf{b}',\mathbf{x}')&=\frac{2}{N_c^2-1}\left\langle\mathrm{tr}\left[V(\mathbf{b})V^\dagger(\mathbf{b}')t^dt^c\right]\left[U(\mathbf{x})U^\dagger(\mathbf{x}')\right]^{cd}\right\rangle_X,
  \end{split}
  \label{eq:real-four-point-operator}
\end{equation}
\begin{equation}
  \begin{split}
  S^{(3)}(\mathbf{b},\mathbf{x};\mathbf{v}')&=\frac{2}{N_c^2-1}\left\langle\mathrm{tr}\left[V^\dagger(\mathbf{v}')t^cV(\mathbf{b})t^d\right]U^{cd}(\mathbf{x})\right\rangle_X,
  \end{split}
  \label{eq:real-three-point-operator}
\end{equation}
\begin{equation}
  \begin{split}
  S^{(2)}(\mathbf{v},\mathbf{v}')&=\frac{1}{N_c}\left\langle\mathrm{tr}\left[V(\mathbf{v})V^\dagger(\mathbf{v}')\right]\right\rangle_X,
  \end{split}
  \label{eq:real-two-point-operator}
\end{equation}
Defining the relative transverse coordinates,
\begin{equation}
  \begin{split}
  &\mathbf{u}=\mathbf{b}-\mathbf{x},\qquad \mathbf{u}'=\mathbf{b}'-\mathbf{x}',\qquad \mathbf{r}=\mathbf{x}-\mathbf{x}', \qquad
  \mathbf{w} = \mathbf{b} - \mathbf{b}'
  \end{split}
  \label{eq:real-transverse-coordinates}
\end{equation}
the Fourier phase becomes
\begin{equation}
  \begin{split}
  &\mathbf{p}_1\cdot(\mathbf{b}-\mathbf{b}')+\mathbf{p}_2\cdot(\mathbf{x}-\mathbf{x}')=\mathbf{p}_1\cdot(\mathbf{u}-\mathbf{u}')+\mathbf q\cdot\mathbf{r}.
  \end{split}
  \label{eq:shifted-fourier-phase}
\end{equation}
For massless partons, the sum over quark helicities and gluon polarizations gives
\begin{equation}
  \begin{split}
  &\sum_{\alpha,\beta,\lambda}\phi_{\alpha\beta}^{\lambda*}(\mathbf{u}')\,\phi_{\alpha\beta}^{\lambda}(\mathbf{u})=\frac{8\pi^2}{p_2^+}\,(1+z^2)\,\frac{\mathbf{u}\cdot\mathbf{u}'}{u^2u'^2}.
  \end{split}
  \label{eq:massless-splitting-overlap}
\end{equation}
The change of variables in Eq.~\eqref{eq:real-transverse-coordinates} has unit Jacobian. Translational invariance gives $\int\mathrm{d}^2\mathbf{x}'=S_\perp$, and we measure all transverse positions relative to $\mathbf{x}'$ in the correlators below. Using $\mathrm dp_i^+=p_i^+\mathrm dy_i$ and integrating over the incoming quark's momentum fraction gives the longitudinal factor
\begin{equation}
  \begin{split}
&p_1^+p_2^+\int_0^1\mathrm{d}x\,f_q(x,\mu^2)\,
 \delta\!\left(x\sqrt{s}-p_1^+-p_2^+\right)
 \frac{8\pi^2(1+z^2)}{p_2^+}\\
\qquad=&8\pi^2(1+z^2)\frac{p_1^+}{\sqrt{s}}f_q(x_p,\mu^2)\\
 \qquad=&8\pi^2 z(1+z^2)x_pf_q(x_p,\mu^2).
  \end{split}
  \label{eq:born-real-and-virtual-contributions-1}
\end{equation}
The projectile-quark contribution to the real-emission yield is then
\begin{equation}
  \begin{split}
 \frac{\mathrm dN_{\rm real}^{qg}}
    {\mathrm dy_1\,\mathrm d^2\mathbf p_1\,
     \mathrm dy_2\,\mathrm d^2\mathbf p_2}
  ={}&\frac{\alpha_s(\mu^2) C_F}{2\pi^2}\,
       x_p f_q(x_p,\mu^2)\,z(1+z^2)\\
  &\times\int
   \frac{\mathrm d^2\mathbf u\,\mathrm d^2\mathbf u'\,\mathrm d^2\mathbf r}
        {(2\pi)^4}\,
   e^{-i\mathbf p_1\cdot(\mathbf u-\mathbf u')-i\mathbf q\cdot\mathbf r}
   \frac{\mathbf u\cdot\mathbf u'}{u^2u'^2}\\
  &\times\Big[
   S^{(4)}(\mathbf r+\mathbf u,\mathbf r;\mathbf u',\mathbf 0)
    -S^{(3)}(\mathbf r+\mathbf u,\mathbf r;z\mathbf u')\\
  &\hspace{1.7em}
    -S^{(3)*}(\mathbf u',\mathbf 0;\mathbf r+z\mathbf u)
    + S^{(2)}(\mathbf r+z\mathbf u,z\mathbf u')\Big].
  \end{split}
  \label{eq:real-relative-coordinate-cross-section}
\end{equation}

The quadrupole, are not independently constrained by data, and their full evaluation is numerically expensive. We therefore use the Gaussian approximation at large $N_c$~\cite{Iancu:2011ns,Iancu:2011nj}, which expresses all Wilson-line correlators above in terms of the fundamental dipole,
\begin{equation}
  \begin{split}
 S^{(4)}(\mathbf r+\mathbf u,\mathbf r;\mathbf u',\mathbf 0)
 & \simeq S_F(\mathbf r)\Biggl[S_F(\mathbf u)S_F(\mathbf u')\\
 &\quad
 - \frac{S_F(\mathbf u)S_F(\mathbf u')-S_F(\mathbf w)S_F(\mathbf r)}
        {\ln\!\bigl[S_F(\mathbf u)S_F(\mathbf u')/
                      \bigl(S_F(\mathbf w)S_F(\mathbf r)\bigr)\bigr]}
   \ln\!\frac{S_F(\mathbf r+\mathbf u)S_F(\mathbf r-\mathbf u')}
               {S_F(\mathbf w)S_F(\mathbf r)}
 \Biggr],
  \end{split}
  \label{eq:real-gaussian-four-point}
\end{equation}

\begin{equation}
  \begin{split}
 S^{(3)}(\mathbf r+\mathbf u,\mathbf r;z\mathbf u')
 & \simeq S_F(\mathbf u)S_F(\mathbf r-z\mathbf u'),
  \end{split}
  \label{eq:born-real-and-virtual-contributions-2}
\end{equation}
\begin{equation}
  \begin{split}
 S^{(3)*}(\mathbf u',\mathbf 0;\mathbf r+z\mathbf u)
 & \simeq S_F(\mathbf r+z\mathbf u)S_F(\mathbf u'),
  \end{split}
  \label{eq:real-three-point-closure}
\end{equation}
\begin{equation}
  \begin{split}
 S^{(2)}(\mathbf r+z\mathbf u,z\mathbf u')
 &= S_F\bigl(\mathbf r+z(\mathbf u-\mathbf u')\bigr).
  \end{split}
  \label{eq:real-two-point-closure}
\end{equation}
For the collinear and rapidity divergence subtractions we use the compact real and virtual kernels at leading color. We take $C_F \to N_c/2$ in the regulated kernels and in their collinear counterterms.

The one-loop amplitudes in Figure~\ref{fig:hybrid-cgc-amplitudes-d} and~\ref{fig:hybrid-cgc-amplitudes-e} interfere with the Born amplitude~\cite{Chirilli:2012jd}. The incoming and outgoing wave-function normalization terms each give $-\tfrac12 S^{(2)}$, and the loop crossing the shock wave gives $S^{(3)}$. The conjugate interference gives an equal contribution. The external quark carries $p^+=x_B\sqrt{s}$ and the gluon in the loop carries $p_g^+=(1-z)p^+$.

Let $\boldsymbol{\rho}=\mathbf{v}-\mathbf{v}'$. From
Eq.~\eqref{eq:real-parent-coordinates}, $\mathbf{x}-\mathbf{v}'=\boldsymbol{\rho}-z\mathbf{u}$. In the large-$N_c$ Gaussian approximation,
\begin{equation}
  S^{(2)}(\mathbf{v},\mathbf{v}')
  -S^{(3)}(\mathbf{b},\mathbf{x};\mathbf{v}')
  \simeq
  S_F(\boldsymbol{\rho},X)
  -S_F(\mathbf{u},X)S_F(\boldsymbol{\rho}-z\mathbf{u},X).
\end{equation}
With this closure, the virtual yield in two transverse dimensions is
\begin{align}
  \frac{\mathrm{d}N_{\mathrm{virt}}^q}
       {\mathrm{d}y\,\mathrm{d}^2\mathbf{p}}
  &=-\frac{2\alpha_s(\mu^2)C_F}{S_\perp}\,x_B f_q(x_B,\mu^2)
    \int_0^{p^+}\!\mathrm{d}p_g^+
    \int\frac{\mathrm{d}^2\mathbf{v}\,\mathrm{d}^2\mathbf{v}'\,
              \mathrm{d}^2\mathbf{u}}{(2\pi)^6}
    \notag\\
  &\quad\times e^{-i\mathbf{p}\cdot(\mathbf{v}-\mathbf{v}')}
    \sum_{\alpha,\beta,\lambda}
      \bigl|\phi_{\alpha\beta}^{\lambda}(\mathbf{u})\bigr|^2
    \bigl[S^{(2)}(\mathbf{v},\mathbf{v}')
          -S^{(3)}(\mathbf{b},\mathbf{x};\mathbf{v}')\bigr]
    \notag\\
  &=-\frac{\alpha_s(\mu^2)C_F}{\pi^2}\,x_B f_q(x_B,\mu^2)
    \int_0^1\!\mathrm{d}z\,\frac{1+z^2}{1-z}
    \int\frac{\mathrm{d}^2\mathbf{u}}{u^2}
    \notag\\
  &\quad\times\int\frac{\mathrm{d}^2\boldsymbol{\rho}}{(2\pi)^2}
    e^{-i\mathbf{p}\cdot\boldsymbol{\rho}}
    \bigl[S_F(\boldsymbol{\rho},X)
      -S_F(\mathbf{u},X)S_F(\boldsymbol{\rho}-z\mathbf{u},X)\bigr].
  \label{eq:virtual-coordinate-yield}
\end{align}
In the second equality we use the overlap in Eq.~\eqref{eq:massless-splitting-overlap} at $\mathbf{u}'=\mathbf{u}$, with $p_2^+=p_g^+$. By transverse translation invariance, the integral over $\mathbf{v}'$ gives $S_\perp$. The change of variable ß$\mathrm{d}p_g^+/p_g^+=-\mathrm{d}z/(1-z)$ reverses the integration limits and gives the longitudinal measure.

Changing the integration variable in the three-point term to
$\boldsymbol\rho-z\mathbf u$ gives the phase $e^{-iz\mathbf p\cdot\mathbf u}$. Using the inverse transform Eq.~\eqref{eq:dipole-inverse-transform}, the $\boldsymbol\rho$ integral becomes
\begin{equation}
  \begin{split}
 &\widetilde S_F(\mathbf p,X)
   \left[1-S_F(\mathbf u,X)e^{-iz\mathbf p\cdot\mathbf u}\right]\\
 &\qquad=\widetilde S_F(\mathbf p,X)
    \int\mathrm d^2\mathbf k\,\widetilde S_F(\mathbf k,X)
       \left[1-e^{i(\mathbf k-z\mathbf p)\cdot\mathbf u}\right].
  \end{split}
  \label{eq:born-real-and-virtual-contributions-6}
\end{equation}
The sine part vanishes upon integration over $\mathbf u$.
The factor $2[1-\cos((\mathbf k-z\mathbf p)\cdot\mathbf u)]$ is
$|1-e^{i(\mathbf k-z\mathbf p)\cdot\mathbf u}|^2$, and the Fourier
transform of $\mathbf u/u^2$ is $-2\pi i\boldsymbol\ell/\ell_T^2$. Using Parseval's identity, the two-dimensional loop factor is written as
\begin{equation}
  \begin{split}
 \int\frac{\mathrm d^2\mathbf u}{u^2}
        [1-\cos((\mathbf k-z\mathbf p)\cdot\mathbf u)]
 =
 \frac{1}{2}\int\mathrm d^2\boldsymbol\ell\,
 \frac{(\mathbf k-z\mathbf p)^2}{\ell_T^2|\boldsymbol\ell-(\mathbf k-z\mathbf p)|^2}.
  \end{split}
  \label{eq:born-real-and-virtual-contributions-7}
\end{equation}
Then the virtual yield in two transverse dimensions become
\begin{equation}
  \begin{split}
 \frac{\mathrm dN_{\rm virt}^{q}}{\mathrm dy\,\mathrm d^2\mathbf p}
 ={}&-\frac{\alpha_s(\mu^2) C_F}{2\pi^2}\,
 x_B f_q(x_B,\mu^2)\,\widetilde S_F(\mathbf p,X)
 \int_0^{1}\mathrm dz\,\frac{1+z^2}{1-z}\\
 &\times\int\mathrm d^2\mathbf k\,\widetilde S_F(\mathbf k,X)
 \int\mathrm d^2\boldsymbol\ell\,
 \frac{(\mathbf k-z\mathbf p)^2}{\ell_T^2|\boldsymbol\ell-(\mathbf k-z\mathbf p)|^2} .
  \end{split}
  \label{eq:virtual-correction}
\end{equation}

\subsection{Initial and final collinear divergence subtractions}
\label{subsec:subtractions}
The real-emission contribution~\eqref{eq:real-relative-coordinate-cross-section} is singular in two regions: when the outgoing quark and gluon become collinear (final state), and when the projectile quark splits long before the target, so that the two daughters scatter independently (initial state, corresponding to the perturbative-splitting contribution to DPS). We remove both singularities by subtracting local terms from the real-emission contribution and add the same terms, integrated over the unobserved parton, to the one-parton contributions, where they are combined with the virtual correction. In this integration, the soft-gluon region $z\to1$ produces in addition a rapidity divergence, which is absorbed into BK evolution. The subtraction terms and the one-parton contributions are evaluated at the same target momentum fraction $X=x_g$, fixed by the observed parton. The change from evaluating the two-parton contribution at its physical target fraction $x_A$ is compensated by finite terms in section~\ref{subsec:finite-hard-weights}. Consistently with the large-$N_c$ closure, we set $C_F=N_c/2$ throughout the regulated calculation, so that the singular terms cancel with a common colour factor. After the singularities have cancelled, we restore the physical value $C_F=4/3$ in the overall colour factor of the $\mathcal{O}(\alpha_s)$ terms. Since this factor multiplies all of them uniformly, it does not affect the cancellations, and it matches the colour factor of the parton-shower emission rates used in the matching of section~\ref{sec:nlo-shower-matching}.

The final-state collinear divergence arises at $\mathbf{P}\to\mathbf{0}$. In this limit,
\begin{equation}
  \begin{split}
  &\left. \frac{\mathrm dN_{\mathrm{real}}^{qg}}
     {\mathrm dy_1\,\mathrm d^2\mathbf p_1\,\mathrm dy_2\,\mathrm d^2\mathbf p_2}
\right|_{S^{(2)}}
\xrightarrow{\mathbf P\to0} \frac{\alpha_s(\mu^2) C_F}{2\pi^2}\,
 x_p f_q(x_p,\mu^2)\,z(1+z^2)\,
 \frac{\widetilde S_F(\mathbf q,X)}{P^2}.
  \end{split}
  \label{eq:final-state-collinear-subtraction-1}
\end{equation}
Since $\mathbf q\to\mathbf{p}_1/z$ in this limit, we construct the subtraction term for the final state collinear subtractuion,
\begin{equation}
  \begin{split}
  &\mathcal C_{\rm F}^{<}
 =\frac{\alpha_s(\mu^2) C_F}{2\pi^2}\,
   x_p f_q(x_p,\mu^2)\,z(1+z^2)\,
   \Theta(\Lambda^2-P^2)\,
   \frac{\widetilde S_F(\mathbf p_1/z,X)}{P^2}.
  \end{split}
  \label{eq:final-collinear-subtraction}
\end{equation}
It reproduces the singular behavior of the real-emission contribution at $\mathbf{P}\to\mathbf{0}$ and vanishes outside the window $P<\Lambda$. Here $\Lambda$ is the common transverse-momentum cutoff in the subtraction terms, and we take $\Lambda=0.2\,\mathrm{GeV}$. The dependence on $\Lambda$ cancels between the subtracted real contribution and the one-parton contributions.

For the initial-state subtraction, we consider large $|\mathbf{u}|$ and $|\mathbf{u}'|$ at fixed $\mathbf r$ and $\mathbf w$, with $0<z<1$. This region describes a splitting long before the target, followed by independent scattering of the two daughters, i.e.\ the perturbative-splitting contribution to double-parton scattering (DPS). In this limit, the four-point correlator factorizes as~\cite{Lappi:2012nh}
\begin{equation}
  \begin{split}
  &S^{(4)}\longrightarrow  S_F(\mathbf{w})\,S_A(\mathbf{r}),
  \end{split}
  \label{eq:dps-correlator-limit}
\end{equation}

with $S_A=S_F^2$ at large $N_c$, and in momentum space
\begin{equation}
  \begin{split}
  &\widetilde{S}_A(\mathbf{k})=\int\mathrm{d}^2\mathbf k'\,\widetilde{S}_F(\mathbf k')\,\widetilde{S}_F(\mathbf{k}-\mathbf k').
  \end{split}
  \label{eq:adjoint-fourier-convolution}
\end{equation}
With $\mathbf n$ the transverse momentum of the gluon before the target, the daughter momentum transfers are
$\mathbf p_1+\mathbf n$ and $\mathbf p_2-\mathbf n$.

Per unit target area, this contribution is

\begin{equation}
  \begin{split}
  &\frac{\mathrm dN_{\rm DPS}^{qg}}
    {\mathrm dy_1\,\mathrm d^2\mathbf p_1\,
     \mathrm dy_2\,\mathrm d^2\mathbf p_2} = \frac{\alpha_s(\mu^2) C_F}{2\pi^2}\,
 x_p f_q(x_p,\mu^2)\,z(1+z^2)
 \int\mathrm d^2\mathbf n\,\frac{\widetilde S_F(\mathbf p_1+\mathbf n)\widetilde S_A(\mathbf p_2-\mathbf n)}{n^2}
  \end{split}
  \label{eq:DPS}
\end{equation}
Its logarithmic divergence is at $\mathbf n=\mathbf 0$, corresponding to the collinear initial splitting.

To subtract the DPS limit, following Ref.~\cite{Lappi:2012nh}, we introduce an auxiliary transverse-distance cutoff $R_\Theta$ and restrict the wave-function overlap to $u,u'>R_\Theta$. The dependence of the subtraction term on $R_\Theta$ cancels in the subtracted two-parton kernel, Eq.~\eqref{eq:subtracted-real-kernel}. The restricted Fourier transform is
\begin{equation}
  \begin{split}
  &\int_{u>R_\Theta}\mathrm d^2\mathbf u\,
   e^{-i\mathbf n\cdot\mathbf u}\frac{\mathbf u}{u^2}
   =-2\pi i\,\frac{\mathbf n}{n^2}J_0(n R_\Theta).
  \end{split}
  \label{eq:initial-window-transform}
\end{equation}
We regulate the remaining infrared divergence at $\mathbf n\to\mathbf 0$ with a lower cutoff $n>\delta$ on the transverse momentum of the initial splitting, imposed in the same way on the real-emission yield, on the window subtraction~\eqref{eq:initial-collinear-subtraction} and on the collinear-limit subtraction~\eqref{eq:dps-reference-subtraction}, so that the dependence on $\delta$ cancels in the final subtracted pair yield~\eqref{eq:subtracted-real-kernel}. The two subtraction terms are
\begin{equation}
  \begin{split}
 \mathcal C_{\rm I}^{<}(\delta)
 &=\frac{\alpha_s(\mu^2) C_F}{2\pi^2}\,
   x_p f_q(x_p,\mu^2)\,z(1+z^2)
   \int_{\delta^2<n^2<\Lambda^2}
   \frac{\mathrm d^2\mathbf n}{n^2}\,J_0^2(n R_\Theta)\,\widetilde S_F(\mathbf p_1+\mathbf n)\widetilde S_A(\mathbf p_2-\mathbf n),
  \end{split}
  \label{eq:initial-collinear-subtraction}
\end{equation}

\begin{equation}
  \begin{split}
 \mathcal C_{\mu_0}(\delta)
 &=\frac{\alpha_s(\mu^2) C_F}{2\pi}\,
   x_p f_q(x_p,\mu^2)\,z(1+z^2)\,
   \widetilde S_F(\mathbf p_1)\widetilde S_A(\mathbf p_2)\ln\frac{\mu_0^2}{\delta^2}.
  \end{split}
  \label{eq:dps-reference-subtraction}
\end{equation}
The term $\mathcal C_{\mu_0}$ assigns the collinear limit of the integrand, $\widetilde S_F(\mathbf p_1)\widetilde S_A(\mathbf p_2)/n^2$, for $n<\mu_0$ to the single-inclusive factorization, where its pole is absorbed into the projectile PDF. We take $\mu_0=2.5\,\mathrm{GeV}$~\cite{Duan:2026jrk} and didn't turn it here. The two subtraction terms have the same dependence on $\delta$ and differ by the finite term
\begin{equation}
  \begin{split}
 \Delta_{\rm DPS}
 &\equiv\lim_{\delta\to0}
   \big[\mathcal C_{\rm I}^{<}(\delta)-\mathcal C_{\mu_0}(\delta)\big]\\
 &=\frac{\alpha_s(\mu^2) C_F}{2\pi^2}\,
   x_p f_q(x_p,\mu^2)\,z(1+z^2)\\
 &\quad\times\bigg[
     \pi\,\widetilde S_F(\mathbf p_1)\widetilde S_A(\mathbf p_2)\ln\frac{\Lambda^2}{\mu_0^2}+\int_{n^2<\Lambda^2}\frac{\mathrm d^2\mathbf n}{n^2}
   \bigg[J_0^2(nR_\Theta)\,\\
 &\qquad\qquad\times \widetilde S_F(\mathbf p_1+\mathbf n)\widetilde S_A(\mathbf p_2-\mathbf n)
   -\widetilde S_F(\mathbf p_1)\widetilde S_A(\mathbf p_2)\bigg]\bigg].
  \end{split}
  \label{eq:dps-finite-completion}
\end{equation}
The integral is finite, because the bracket vanishes at $\mathbf n=\mathbf 0$ and its term linear in $\mathbf n$ vanishes after the angular integration. As a result, the subtracted pair yield retains the full perturbative-splitting DPS contribution for $n>\mu_0$ and only a finite remainder for $n<\mu_0$. The scale $\mu_0$ thus fixes how this contribution is divided between the one-parton and pair sectors. The single-inclusive spectrum is independent of $\mu_0$, whereas the DPS pedestal of the dihadron correlation depends on it.

Combining the final- and initial-state subtractions, we define the subtracted pair yield
\begin{equation}
  \begin{split}
  \frac{\mathrm dN_{\rm sub}^{qg}(X,\mu^2)}{\mathrm dy_1\,\mathrm d^2\mathbf p_1\,\mathrm dy_2\,\mathrm d^2\mathbf p_2}
  ={}&\lim_{\delta\to0}\left[\frac{\mathrm dN_{\rm real}^{qg}(\delta)}{\mathrm dy_1\,\mathrm d^2\mathbf p_1\,\mathrm dy_2\,\mathrm d^2\mathbf p_2}-\mathcal C_{\rm F}^{<}-\mathcal C_{\rm I}^{<}(\delta)+\Delta_{\rm DPS}\right]\\
  ={}&\lim_{\delta\to0}\left[\frac{\mathrm dN_{\rm real}^{qg}(\delta)}{\mathrm dy_1\,\mathrm d^2\mathbf p_1\,\mathrm dy_2\,\mathrm d^2\mathbf p_2}-\mathcal C_{\rm F}^{<}-\mathcal C_{\mu_0}(\delta)\right],
  \end{split}
  \label{eq:subtracted-real-kernel}
\end{equation}
where, in $\mathrm dN_{\rm real}^{qg}(\delta)$, the large-separation region is regulated by the same cutoff $n>\delta$ on the transverse momentum of the initial splitting as in eqs.~\eqref{eq:initial-collinear-subtraction} and~\eqref{eq:dps-reference-subtraction}. The term $\mathcal C_{\rm F}^{<}$ removes the non-integrable $1/P^2$ behaviour at $\mathbf P\to\mathbf 0$, and $\mathcal C_{\mu_0}$ removes the logarithmic divergence in $\delta$, so that the limit $\delta\to0$ exists and the subtracted pair yield is integrable over the unobserved parton. The first line shows the local window subtraction $\mathcal C_{\rm I}^{<}$ together with the finite correction $\Delta_{\rm DPS}$, by Eq.~\eqref{eq:dps-finite-completion}, the two combine into $\mathcal C_{\mu_0}$, which does not depend on $R_\Theta$. It retains the perturbative-splitting DPS contribution for $n>\mu_0$.

\subsection{NLO single-inclusive cross section}
\label{subsec:nlo-single-inclusive}
For the NLO single-inclusive spectrum, we integrate over the full transverse-momentum range of the unobserved parton and evaluate the target correlators at a common $X$, with $X=x_g$ in the small-$x$ domain. We impose the kinematic cuts on the resolved $qg$ pair in section~\ref{subsec:finite-hard-weights}.

To integrate the subtraction terms, we denote by $\boldsymbol\ell$ the transverse momentum and by $y_{\rm unobs}$ the rapidity of the unobserved parton, and by $\xi=x_B/x_p$ the fraction of the parent plus momentum carried by the observed parton. The two-parton variables $(\mathbf p_1,\mathbf p_2,z)$ are then $(\mathbf p,\boldsymbol\ell,\xi)$ for an observed quark and $(\boldsymbol\ell,\mathbf p,1-\xi)$ for an observed gluon. At fixed observed momentum, the rapidity and transverse Jacobians are
\begin{equation}
  |\mathrm dy_{\rm unobs}|=\frac{\mathrm d\xi}{\xi(1-\xi)},\qquad \mathrm d^{2-2\epsilon}\boldsymbol\ell=\frac{\mathrm d^{2-2\epsilon}\mathbf P}{\xi^{2-2\epsilon}}.
  \label{eq:daughter-transverse-jacobians}
\end{equation}
Projectile PDF has the $0<x_p<1$, thus the real-emission terms contribute only for $\xi>x_B$. For the observed quark, we nevertheless write the $\xi$ integrals from $0$ to $1$, because the virtual correction, which is combined with them below, runs over the full range.

With $C_F$ factored out, the unregularized splitting functions and their forms in conventional dimensional regularization are
\begin{equation}
  P_{qq}(\xi)=\frac{1+\xi^2}{1-\xi},\qquad P_{gq}(\xi)=\frac{1+(1-\xi)^2}{\xi},
  \label{eq:unregularized-splitting-functions}
\end{equation}
\begin{equation}
  P_{qq}^{\epsilon}(\xi)=P_{qq}(\xi)-\epsilon(1-\xi),\qquad P_{gq}^{\epsilon}(\xi)=P_{gq}(\xi)-\epsilon\xi.
  \label{eq:dimensional-splitting-functions}
\end{equation}
We use the transverse measure
\begin{equation}
  \mathrm d\Pi_\epsilon(\mathbf k)=\frac{(4\pi\mu^2)^\epsilon}{\pi^{1-\epsilon}}\,\mathrm d^{2-2\epsilon}\mathbf k,
  \label{eq:dimensional-measure}
\end{equation}
with $1/\bar\epsilon=1/\epsilon-\gamma_E+\ln4\pi$, and the two basic integrals
\begin{align}
  \int_{k^2<L^2}\frac{\mathrm d\Pi_\epsilon(\mathbf k)}{k^2}&=-\frac{1}{\bar\epsilon}+\ln\frac{L^2}{\mu^2}+\mathcal O(\epsilon),
  \label{eq:dimensional-disk-integral}\\
  \int\mathrm d\Pi_\epsilon(\boldsymbol\ell)\,\frac{\Delta^2}{\ell_T^2|\boldsymbol\ell-\boldsymbol\Delta|^2}&=-\frac{2}{\bar\epsilon}+2\ln\frac{\Delta^2}{\mu^2}+\mathcal O(\epsilon).
  \label{eq:virtual-transverse-integral}
\end{align}
The first integral gives the poles of the real-emission subtraction terms, and the second the pole of the virtual correction.

For a function $F$ of the two outgoing parton momenta, we define the projection onto the observed parton $j$, with transverse momentum $\mathbf p$ and rapidity $y$, by integrating over the momentum of the unobserved parton,
\begin{equation}
  (\mathcal M_{j}F)(\mathbf p,y)=\int\mathrm dy_{\rm unobs}\,\mathrm d^2\boldsymbol\ell\,\left.F\right|_{j\ \mathrm{observed}},\qquad j=q,g.
  \label{eq:single-inclusive-projection}
\end{equation}
We evaluate the transverse integrals in $2-2\epsilon$ dimensions, which replaces the infrared cutoff $\delta$, while keeping the rapidity cutoff on the longitudinal integral fixed. Since the subtracted pair yield is finite, the real-emission poles come entirely from the projected subtraction terms, i.e.\ from the final-state term~\eqref{eq:final-collinear-subtraction} and the initial-state combination $\mathcal C_{\rm I}^{<}-\Delta_{\rm DPS}$ of eqs.~\eqref{eq:initial-collinear-subtraction} and~\eqref{eq:dps-finite-completion}:
\begin{equation}
  \left.\frac{\mathrm dN_{\rm real}^{j}}{\mathrm dy\,\mathrm d^2\mathbf p}\right|_{\rm pole}=\left.\mathcal M_{j}\bigl[\mathcal C_{\rm I}^{<}+\mathcal C_{\rm F}^{<}-\Delta_{\rm DPS}\bigr]\right|_{\rm pole},\qquad j=q,g.
  \label{eq:real-collinear-poles}
\end{equation}

To evaluate the virtual correction in $2-2\epsilon$ dimensions, we move one factor of $1/\pi$ from the prefactor of Eq.~\eqref{eq:virtual-correction} into the loop measure, and replace $\mathrm d^2\boldsymbol\ell/\pi$ by $\mathrm d\Pi_\epsilon(\boldsymbol\ell)$ and $(1+z^2)/(1-z)$ by $P_{qq}^{\epsilon}(z)$. Equation~\eqref{eq:virtual-transverse-integral} then gives~\cite{Chirilli:2012jd}
\begin{equation}
  \left.\frac{\mathrm dN_{\rm virt}^q}{\mathrm dy\,\mathrm d^2\mathbf p}\right|_{\rm pole}=+\frac{\alpha_s(\mu^2)C_F}{2\pi\bar\epsilon}\,2x_Bf_q(x_B,\mu^2)\,\widetilde S_F(\mathbf p,X)\int_0^1\mathrm d\xi\,P_{qq}(\xi).
  \label{eq:integrated-counterterms-and-collinear-poles-1}
\end{equation}
For an observed quark, adding the virtual pole to the real-emission poles turns $P_{qq}$ into a plus distribution, because the virtual term supplies exactly the endpoint value at $\xi=1$. The remaining poles are
\begin{equation}
  \begin{split}
 \left.\frac{\mathrm dN^q}
   {\mathrm dy\,\mathrm d^2\mathbf p}\right|_{\rm pole}
   ={}& \left.\frac{\mathrm dN_{\rm real}^q+\mathrm dN_{\rm virt}^q}
   {\mathrm dy\,\mathrm d^2\mathbf p}\right|_{\rm pole}\\
 ={}&-\frac{\alpha_s(\mu^2) C_F}{2\pi\bar\epsilon}
 \int_0^1\mathrm d\xi\,[P_{qq}(\xi)]_+\,
    x_p f_q(x_p,\mu^2)
 \left[\widetilde S_F(\mathbf p,X)
    +\frac{\widetilde S_F(\mathbf p/\xi,X)}{\xi^2}\right],
  \end{split}
  \label{eq:quark-collinear-poles}
\end{equation}
\begin{equation}
  \begin{split}
 \left.\frac{\mathrm dN^g}
   {\mathrm dy\,\mathrm d^2\mathbf p}\right|_{\rm pole}
 ={}&-\frac{\alpha_s(\mu^2) C_F}{2\pi\bar\epsilon}
 \int_{x_B}^1\mathrm d\xi\,P_{gq}(\xi)\,
    x_p f_q(x_p,\mu^2)
 \left[\widetilde S_A(\mathbf p,X)
    +\frac{\widetilde S_F(\mathbf p/\xi,X)}{\xi^2}\right].
  \end{split}
  \label{eq:gluon-collinear-poles}
\end{equation}
where the gluon receives no virtual correction, and the plus prescription acts on the whole splitting function,
\begin{equation}
  \int_0^1\mathrm d\xi\,[P_{qq}(\xi)]_+\,\varphi(\xi)=\int_0^1\mathrm d\xi\,\frac{1+\xi^2}{1-\xi}\,\bigl[\varphi(\xi)-\varphi(1)\bigr].
  \label{eq:quark-plus-distribution}
\end{equation}
In both channels, the first term in the square brackets is the initial-state pole and the second the final-state pole.

Each pole is cancelled by an $\overline{\mathrm{MS}}$ counterterm of the same form~\cite{Chirilli:2012jd}. For the initial-state pole, expressing the bare projectile PDF in the Born cross section in terms of the $\overline{\mathrm{MS}}$ PDF gives a pole of opposite sign; its convolution contains $x_B\,\mathrm d\xi/\xi=x_p\,\mathrm d\xi$, which reproduces the factor $x_pf_q(x_p)$. For the final-state pole, the collinear parent has the same rapidity as the observed daughter but transverse momentum $\mathbf p/\xi$; changing to the observed momentum $\mathbf p$ gives the Jacobian $1/\xi^2$. For an observed quark, the two counterterms are therefore
\begin{align}
  \left.\frac{\mathrm dN^q}{\mathrm dy\,\mathrm d^2\mathbf p}\right|_{\rm PDF\,ct}&=\frac{\alpha_s(\mu^2)C_F}{2\pi\bar\epsilon}\int_0^1\mathrm d\xi\,[P_{qq}(\xi)]_+\,x_pf_q(x_p,\mu^2)\,\widetilde S_F(\mathbf p,X),
  \label{eq:integrated-counterterms-and-collinear-poles-2}\\
  \left.\frac{\mathrm dN^q}{\mathrm dy\,\mathrm d^2\mathbf p}\right|_{\rm FS\,ct}&=\frac{\alpha_s(\mu^2)C_F}{2\pi\bar\epsilon}\int_0^1\mathrm d\xi\,[P_{qq}(\xi)]_+\,x_pf_q(x_p,\mu^2)\,\frac{\widetilde S_F(\mathbf p/\xi,X)}{\xi^2}.
  \label{eq:integrated-counterterms-and-collinear-poles-3}
\end{align}
For an observed gluon, the initial-state counterterm comes from quark-to-gluon mixing in the PDF, which brings the adjoint dipole of the gluon scattering off the target, and the final-state parent is a quark:
\begin{align}
  \left.\frac{\mathrm dN^g}{\mathrm dy\,\mathrm d^2\mathbf p}\right|_{\rm PDF\,ct}&=\frac{\alpha_s(\mu^2)C_F}{2\pi\bar\epsilon}\int_{x_B}^1\mathrm d\xi\,P_{gq}(\xi)\,x_pf_q(x_p,\mu^2)\,\widetilde S_A(\mathbf p,X),
  \label{eq:integrated-counterterms-and-collinear-poles-4}\\
  \left.\frac{\mathrm dN^g}{\mathrm dy\,\mathrm d^2\mathbf p}\right|_{\rm FS\,ct}&=\frac{\alpha_s(\mu^2)C_F}{2\pi\bar\epsilon}\int_{x_B}^1\mathrm d\xi\,P_{gq}(\xi)\,x_pf_q(x_p,\mu^2)\,\frac{\widetilde S_F(\mathbf p/\xi,X)}{\xi^2}.
  \label{eq:integrated-counterterms-and-collinear-poles-5}
\end{align}
Comparing with eqs.~\eqref{eq:quark-collinear-poles} and~\eqref{eq:gluon-collinear-poles}, the initial-state counterterm cancels the first term in the square brackets and the final-state counterterm the second, so that
\begin{equation}
  \left.\frac{\mathrm dN^{j}}{\mathrm dy\,\mathrm d^2\mathbf p}\right|_{\rm pole}+\left.\frac{\mathrm dN^{j}}{\mathrm dy\,\mathrm d^2\mathbf p}\right|_{\rm PDF\,ct}+\left.\frac{\mathrm dN^{j}}{\mathrm dy\,\mathrm d^2\mathbf p}\right|_{\rm FS\,ct}=0,\qquad j=q,g.
  \label{eq:integrated-counterterms-and-collinear-poles-6}
\end{equation}
The collinear poles therefore cancel in both channels. In Ref.~\cite{Chirilli:2012jd}, the final-state counterterm is absorbed into the fragmentation functions; here, the final-state collinear region is instead generated by the parton shower, and the partonic yields are defined in the $\overline{\mathrm{MS}}$ scheme at the scale $\mu$.

After the collinear poles are removed, the quark spectrum still contains a logarithm of the rapidity cutoff $\rho$, from the soft-gluon endpoint $\xi\to1$. To extract this logarithm, we define the one-parton contributions at fixed $X$ and $\mu$ after collinear factorization,
\begin{align}
  \frac{\mathrm dN_{\rm coll}^{q}(\rho)}{\mathrm dy\,\mathrm d^2\mathbf p}&=\left.\frac{\mathrm dN_{\rm LO}^{q}}{\mathrm dy\,\mathrm d^2\mathbf p}\right|_{\rm bare}+\left[\left.\mathcal M_q\bigl[\mathcal C_{\rm I}^{<}+\mathcal C_{\rm F}^{<}-\Delta_{\rm DPS}\bigr]\right|_{\xi<1-\rho}+\frac{\mathrm dN_{\rm virt}^{q}(\rho)}{\mathrm dy\,\mathrm d^2\mathbf p}\right]_{\overline{\mathrm{MS}}},
  \label{eq:quark-collinear-contribution}\\
  \frac{\mathrm dN_{\rm coll}^{g}}{\mathrm dy\,\mathrm d^2\mathbf p}&=\Bigl[\mathcal M_g\bigl[\mathcal C_{\rm I}^{<}+\mathcal C_{\rm F}^{<}-\Delta_{\rm DPS}\bigr]\Bigr]_{\overline{\mathrm{MS}}},
  \label{eq:gluon-collinear-contribution}
\end{align}
where the brackets $[\cdots]_{\overline{\mathrm{MS}}}$ include the PDF and final-state counterterms in eqs.~\eqref{eq:integrated-counterterms-and-collinear-poles-2}--\eqref{eq:integrated-counterterms-and-collinear-poles-5}, and the initial-state combination $\mathcal C_{\rm I}^{<}-\Delta_{\rm DPS}$ reduces to $\mathcal C_{\mu_0}$ in the limit $\delta\to0$, Eq.~\eqref{eq:dps-finite-completion}. The label ``bare'' on the Born term indicates that it contains the target dipole $\widetilde S_F^{(0)}(\mathbf p;\rho)$ before rapidity renormalization, while the projectile PDF $f_q(x_B,\mu^2)$ is already in the $\overline{\mathrm{MS}}$ scheme. The virtual loop and the quark projection use the same cutoff $\xi<1-\rho$. In the gluon projection, the corresponding cutoff is $\xi>\rho$, which is automatically satisfied for $\rho<x_B$, since the real integral starts at $\xi=x_B$.

In the quark channel, the factor $1/(1-\xi)$ appears both in the splitting kernel of $\mathrm dN_{\rm coll}^q(\rho)$ and in the longitudinal Jacobian~\eqref{eq:daughter-transverse-jacobians} of the pair projection. At fixed nonzero $\ell_T$, the unobserved gluon has $\ell^+=(1-\xi)x_B\sqrt{s}/\xi$, so that its rapidity tends to $-\infty$ as $\xi\to1$. For a smooth function $\varphi$ and a fixed lower limit $0\le a<1$, separating the endpoint value gives
\begin{equation}
  \begin{split}
  \int_a^{1-\rho}\frac{\mathrm d\xi\,\varphi(\xi)}{1-\xi}&=\int_a^1\frac{\mathrm d\xi\,[\varphi(\xi)-\varphi(1)]}{1-\xi}+\varphi(1)\ln\frac{1-a}{\rho}+\mathcal O(\rho)\\
  &=\int_a^1\mathrm d\xi\left[\frac{1}{1-\xi}\right]_+\varphi(\xi)+\varphi(1)\ln\frac{1}{\rho}+\mathcal O(\rho),
  \end{split}
  \label{eq:real-rapidity-plus-subtraction}
\end{equation}
where the plus distribution is defined on $[0,1]$. The coefficient of $\ln(1/\rho)$ is thus the endpoint value $\varphi(1)$. In the gluon projection, the factor $1-\xi$ in the real numerator cancels the factor $1/(1-\xi)$ in the measure, and no logarithm arises.

Denoting by $[\cdots]_{\ln(1/\rho)}$ the coefficient of $\ln(1/\rho)$, Eq.~\eqref{eq:real-rapidity-plus-subtraction} gives for the pair contribution
\begin{equation}
  \left[\left.\mathcal M_q\left[\frac{\mathrm dN_{\rm sub}^{qg}(X,\mu^2)}{\mathrm dy_1\,\mathrm d^2\mathbf p_1\,\mathrm dy_2\,\mathrm d^2\mathbf p_2}\right]\right|_{\xi<1-\rho}\right]_{\ln(1/\rho)}=\int\mathrm d^2\boldsymbol\ell\left[\frac{1}{\xi}\,\frac{\mathrm dN_{\rm sub}^{qg}(X,\mu^2)}{\mathrm dy_1\,\mathrm d^2\mathbf p_1\,\mathrm dy_2\,\mathrm d^2\mathbf p_2}\right]_{\substack{\mathbf p_1=\mathbf p,\ y_1=y\\ \mathbf p_2=\boldsymbol\ell,\ \xi\to1^-}},
  \label{eq:pair-rapidity-coefficient}
\end{equation}
with the endpoint taken at fixed $\boldsymbol\ell$, $X$ and $\mu$, and $\mathcal M_q$ integrates over the unobserved gluon, as defined in Eq.~\eqref{eq:single-inclusive-projection}. The remaining term with $[1/(1-\xi)]_+$ stays in the finite pair projection. For the one-parton contribution, the two integrated subtraction terms and the virtual loop give
\begin{equation}
  \begin{split}
  \left[\frac{\mathrm dN_{\rm coll}^{q}(\rho)}{\mathrm dy\,\mathrm d^2\mathbf p}-\left.\frac{\mathrm dN_{\rm LO}^{q}}{\mathrm dy\,\mathrm d^2\mathbf p}\right|_{\rm bare}\right]_{\ln(1/\rho)}={}&\frac{\alpha_s(\mu^2)N_c}{2\pi}\,x_Bf_q(x_B,\mu^2)\,\widetilde S_F(\mathbf p,X)\\
  &\times\left[\ln\frac{\mu_0^2}{\mu^2}+\ln\frac{\Lambda^2}{\mu^2}-2\int\mathrm d^2\mathbf k\,\widetilde S_F(\mathbf k,X)\ln\frac{|\mathbf k-\mathbf p|^2}{\mu^2}\right],
  \end{split}
  \label{eq:rapidity-subtraction-and-the-nlo-spectrum-1}
\end{equation}
where both collinear terms contain the same dipole at $\xi=1$, and $C_F=N_c/2$ as specified in section~\ref{subsec:subtractions}.

We now add the one-parton and pair coefficients. In the sum, the subtraction terms cancel with the same regulators,
\begin{equation}
  \left.\mathcal M_q\left[\frac{\mathrm dN_{\rm sub}^{qg}-\mathrm dN_{\rm real}^{qg}}{\mathrm dy_1\,\mathrm d^2\mathbf p_1\,\mathrm dy_2\,\mathrm d^2\mathbf p_2}+\mathcal C_{\rm F}^{<}+\mathcal C_{\rm I}^{<}-\Delta_{\rm DPS}\right]\right|_{\xi<1-\rho}=0.
  \label{eq:projected-subtraction-cancellation}
\end{equation}
The total coefficient therefore comes from the full real-emission and virtual terms alone, which we now evaluate at the endpoint. In the real term, $\int\mathrm d^2\boldsymbol\ell\,e^{-i\boldsymbol\ell\cdot\mathbf r}=(2\pi)^2\delta^{(2)}(\mathbf r)$ sets $\mathbf x'=\mathbf x$, and at $\xi=1$ we have $\mathbf w=\mathbf u-\mathbf u'$. The four- and two-point correlators then both reduce to $S_F(\mathbf w,X)$, and each three-point correlator to $S_F(\mathbf u,X)S_F(\mathbf u',X)$, so that the Wilson-line combination in Eq.~\eqref{eq:real-relative-coordinate-cross-section} becomes
\begin{equation}
  \Bigl[S^{(4)}-S^{(3)}-S^{(3)*}+S^{(2)}\Bigr]_{\xi=1,\,\mathbf r=\mathbf 0}=2\bigl[S_F(\mathbf w,X)-S_F(\mathbf u,X)S_F(\mathbf u',X)\bigr].
  \label{eq:rapidity-subtraction-and-the-nlo-spectrum-2}
\end{equation}
In the real term, this difference multiplies the wave-function overlap $\mathbf u\cdot\mathbf u'/(u^2u'^2)$. In the virtual loop, the two wave functions on the same side of the cut have equal transverse separations, which gives $1/u^2$, and the mirror diagram gives $1/u'^2$. Including the sign of the virtual correction and factoring out $S_F(\mathbf u,X)S_F(\mathbf u',X)-S_F(\mathbf w,X)$, the two wave-function factors combine into
\begin{equation}
  \underbrace{-\frac{2\,\mathbf u\cdot\mathbf u'}{u^2u'^2}}_{\rm real}+\underbrace{\left(\frac{1}{u^2}+\frac{1}{u'^2}\right)}_{\rm virtual}=\frac{w^2}{u^2u'^2}.
  \label{eq:rapidity-subtraction-and-the-nlo-spectrum-3}
\end{equation}
This is the leading-colour BK kernel~\cite{Chirilli:2011km,Chirilli:2012jd},
\begin{equation}
  \left.\frac{\partial S_F(\mathbf w,X)}{\partial\ln(1/X)}\right|_{\rm BK}=\frac{\alpha_s(\mu^2)N_c}{2\pi^2}\int\mathrm d^2\mathbf u\,\frac{w^2}{u^2u'^2}\,\bigl[S_F(\mathbf u,X)S_F(\mathbf u',X)-S_F(\mathbf w,X)\bigr],\qquad \mathbf u'=\mathbf u-\mathbf w.
  \label{eq:bk-rapidity-residue}
\end{equation}
After Fourier transformation in $\mathbf w$, the total coefficient of $\ln(1/\rho)$ in the one-parton and pair contributions is
\begin{equation}
  \left[\frac{\mathrm dN_{\rm coll}^{q}(\rho)}{\mathrm dy\,\mathrm d^2\mathbf p}-\left.\frac{\mathrm dN_{\rm LO}^{q}}{\mathrm dy\,\mathrm d^2\mathbf p}\right|_{\rm bare}+\left.\mathcal M_q\left[\frac{\mathrm dN_{\rm sub}^{qg}(X,\mu^2)}{\mathrm dy_1\,\mathrm d^2\mathbf p_1\,\mathrm dy_2\,\mathrm d^2\mathbf p_2}\right]\right|_{\xi<1-\rho}\right]_{\ln(1/\rho)}=x_Bf_q(x_B,\mu^2)\left.\frac{\partial\widetilde S_F(\mathbf p,X)}{\partial\ln(1/X)}\right|_{\rm BK}.
  \label{eq:rapidity-subtraction-and-the-nlo-spectrum-4}
\end{equation}

Finally, expressing the bare dipole in the Born term in terms of the renormalized dipole gives the opposite coefficient,
\begin{equation}
  \Bigl[\widetilde S_F^{(0)}(\mathbf p;\rho)-\widetilde S_F(\mathbf p,X)\Bigr]_{\ln(1/\rho)}=-\left.\frac{\partial\widetilde S_F(\mathbf p,X)}{\partial\ln(1/X)}\right|_{\rm BK},
  \label{eq:rapidity-subtraction-and-the-nlo-spectrum-5}
\end{equation}
which, multiplied by $x_Bf_q(x_B,\mu^2)$, cancels the logarithm of Eq.~\eqref{eq:rapidity-subtraction-and-the-nlo-spectrum-4}. The rapidity divergence is thus absorbed into the BK evolution of the target dipole.

At finite energy and fixed $\ell_T$, the available target momentum limits how close $\xi$ can get to $1$. The unobserved gluon takes the minus-momentum fraction $\ell^-/\sqrt{s}=\xi\ell_T^2/[(1-\xi)x_Bs]$ from the target. In the soft, small-$x_g$ limit, the bound $x_g+\ell^-/\sqrt{s}\le1$ gives $1-\xi\gtrsim\ell_T^2/(x_Bs)$, so that the rapidity cutoff $\rho$ is replaced by $\ell_T^2/(x_Bs)$, and the endpoint logarithm becomes~\cite{Watanabe:2015tja}
\begin{equation}
  \int_0^{1-\ell_T^2/(x_Bs)}\frac{\mathrm d\xi}{1-\xi}=\ln\frac{x_Bs}{\ell_T^2}=\ln\frac{1}{x_g}+\ln\frac{p_T^2}{\ell_T^2}.
  \label{eq:finite-kinematical-logarithm}
\end{equation}
The first term is independent of $\boldsymbol\ell$ and has the same coefficient as $\ln(1/\rho)$ in the cutoff calculation. It is absorbed into BK evolution. The transverse logarithm $\ln(p_T^2/\ell_T^2)$ remains in the finite quark yield.

After the subtractions, which are performed at leading colour, we multiply the finite NLO terms by $2C_F/N_c$, i.e.\ we use $C_F=4/3$ for $N_c=3$. With this convention, the transverse convolution of the remaining logarithm gives
\begin{equation}
  \begin{split}
  L_q^{\rm KC}={}&\frac{\alpha_s(\mu^2)C_Fx_Bf_q(x_B,\mu^2)}{\pi^2}\Bigg\{2\int\frac{\mathrm d^2\boldsymbol\ell}{\ell_T^2}\ln\frac{p_T^2}{\ell_T^2}\left[\widetilde S_F(\mathbf p-\boldsymbol\ell,X)-\widetilde S_F(\mathbf p,X)\,\Theta(p_T^2-\ell_T^2)\right]\\
  &+\pi\,\widetilde S_F(\mathbf p,X)\int\mathrm d^2\mathbf k\,\widetilde S_F(\mathbf k,X)\ln^2\frac{p_T^2}{|\mathbf p-\mathbf k|^2}\\
  &-2\int\mathrm d^2\mathbf k\,\mathrm d^2\mathbf k'\,\widetilde S_F(\mathbf k,X)\,\widetilde S_F(\mathbf k',X)\,\frac{(\mathbf p-\mathbf k)\cdot(\mathbf p-\mathbf k')}{|\mathbf p-\mathbf k|^2\,|\mathbf p-\mathbf k'|^2}\ln\frac{p_T^2}{|\mathbf p-\mathbf k'|^2}\Bigg\}.
  \end{split}
  \label{eq:finite-kinematical-constraint}
\end{equation}
The two terms in the first square bracket diverge separately at $\boldsymbol\ell\to\mathbf 0$ and are combined in the integrand before integration.

We next turn to the one-parton contributions. The finite quark terms from the subtractions and the virtual correction use the plus prescription of Eq.~\eqref{eq:real-rapidity-plus-subtraction}, which is related to the plus distribution of the splitting function by
\begin{equation}
  (1+\xi^2)\left[\frac{1}{1-\xi}\right]_+=[P_{qq}(\xi)]_+-\frac{3}{2}\,\delta(1-\xi).
  \label{eq:rapidity-subtraction-and-the-nlo-spectrum-6}
\end{equation}
Combining these terms with the Born contribution evaluated with the renormalized dipole gives
\begin{equation}
  \begin{split}
  \frac{\mathrm dN_{\rm coll}^{q}}{\mathrm dy\,\mathrm d^2\mathbf p}={}&x_Bf_q(x_B,\mu^2)\,\widetilde S_F(\mathbf p,X)+\frac{\alpha_s(\mu^2)C_F}{2\pi}\int_0^1\mathrm d\xi\,(1+\xi^2)\left[\frac{1}{1-\xi}\right]_+\Bigg\{x_pf_q(x_p,\mu^2)\,\widetilde S_F(\mathbf p,X)\ln\frac{\mu_0^2}{\mu^2} \\
  &+\frac{x_pf_q(x_p,\mu^2)}{\xi^2}\,\widetilde S_F(\mathbf p/\xi,X)\ln\frac{\Lambda^2}{\xi^2\mu^2}
  -2x_Bf_q(x_B,\mu^2)\,\widetilde S_F(\mathbf p,X)\int\mathrm d^2\mathbf k\,\widetilde S_F(\mathbf k,X)\ln\frac{|\mathbf k-\xi\mathbf p|^2}{\mu^2}\Bigg\}\\
  &+\frac{\alpha_s(\mu^2)C_F}{2\pi}\int_0^1\mathrm d\xi\,(1-\xi)\times\\
  &\left\{x_pf_q(x_p,\mu^2)\left[\widetilde S_F(\mathbf p,X)+\frac{\widetilde S_F(\mathbf p/\xi,X)}{\xi^2}\right]-2x_Bf_q(x_B,\mu^2)\,\widetilde S_F(\mathbf p,X)\right\}.
  \end{split}
  \label{eq:explicit-finite-quark-core}
\end{equation}
For an observed gluon, the argument of the fundamental dipole in Eq.~\eqref{eq:final-collinear-subtraction} becomes $\boldsymbol\ell/(1-\xi)=\mathbf p/\xi+\mathbf P/[\xi(1-\xi)]$. It can be set to $\mathbf p/\xi$ in the pole, but the full argument is kept in the finite transverse integral, which gives
\begin{equation}
  \begin{split}
  \frac{\mathrm dN_{\rm coll}^{g}}{\mathrm dy\,\mathrm d^2\mathbf p}={}&\frac{\alpha_s(\mu^2)C_F}{2\pi}\int_{x_B}^1\mathrm d\xi\,x_pf_q(x_p,\mu^2)\Bigg\{P_{gq}(\xi)\,\widetilde S_A(\mathbf p,X)\ln\frac{\mu_0^2}{\mu^2}+\frac{P_{gq}(\xi)}{\xi^2}\,\widetilde S_F(\mathbf p/\xi,X)\ln\frac{\Lambda^2}{\xi^2\mu^2}\\
  &+\frac{P_{gq}(\xi)}{\xi^2}\int_{P^2<\Lambda^2}\frac{\mathrm d^2\mathbf P}{\pi P^2}\left[\widetilde S_F\!\left(\frac{\mathbf p}{\xi}+\frac{\mathbf P}{\xi(1-\xi)},X\right)-\widetilde S_F(\mathbf p/\xi,X)\right]\\
  &+\xi\left[\widetilde S_A(\mathbf p,X)+\frac{\widetilde S_F(\mathbf p/\xi,X)}{\xi^2}\right]\Bigg\}.
  \end{split}
  \label{eq:gluon-collinear-finite-core}
\end{equation}
In both channels, the terms proportional to $1-\xi$ and $\xi$ arise from the $\mathcal O(\epsilon)$ parts of the splitting functions~\eqref{eq:dimensional-splitting-functions}, multiplied by the collinear poles, and the logarithms of $\xi^2$ from the $\epsilon$-dependence of the transverse Jacobian~\eqref{eq:daughter-transverse-jacobians}.

Finally, we add the projection of the subtracted pair yield at fixed $X$ and $\mu$ and, for the quark, the kinematical-constraint term $L_q^{\rm KC}$. Using the plus prescription~\eqref{eq:real-rapidity-plus-subtraction} for the quark, the NLO single-inclusive spectra are
\begin{align}
  \frac{\mathrm dN_{\rm NLO}^{q}}{\mathrm dy\,\mathrm d^2\mathbf p}&=\frac{\mathrm dN_{\rm coll}^{q}}{\mathrm dy\,\mathrm d^2\mathbf p}+L_q^{\rm KC}+\int\mathrm d^2\boldsymbol\ell\int_{x_B}^1\frac{\mathrm d\xi}{\xi}\left[\frac{1}{1-\xi}\right]_+\left.\frac{\mathrm dN_{\rm sub}^{qg}(X,\mu^2)}{\mathrm dy_1\,\mathrm d^2\mathbf p_1\,\mathrm dy_2\,\mathrm d^2\mathbf p_2}\right|_{\mathbf p_1=\mathbf p,\,y_1=y},
  \label{eq:reference-inclusive-quark}\\
  \frac{\mathrm dN_{\rm NLO}^{g}}{\mathrm dy\,\mathrm d^2\mathbf p}&=\frac{\mathrm dN_{\rm coll}^{g}}{\mathrm dy\,\mathrm d^2\mathbf p}+\int\mathrm d^2\boldsymbol\ell\int_{x_B}^1\frac{\mathrm d\xi}{\xi(1-\xi)}\left.\frac{\mathrm dN_{\rm sub}^{qg}(X,\mu^2)}{\mathrm dy_1\,\mathrm d^2\mathbf p_1\,\mathrm dy_2\,\mathrm d^2\mathbf p_2}\right|_{\mathbf p_2=\mathbf p,\,y_2=y}.
  \label{eq:reference-inclusive-gluon}
\end{align}
The dependence on $\Lambda$ and $\mu_0$ cancels between the integrated subtraction terms in $\mathrm dN_{\rm coll}^{j}$ and the projected pair yield. 

\subsection{Differential quark--gluon cross section}
\label{subsec:finite-hard-weights}
The NLO spectra above are evaluated at a target fraction $X$ fixed by the observed parton. For event generation, however, the pair yield must be a single function of the two-parton kinematics. If $x_g$ were computed from the observed parton alone, the same quark--gluon pair would be assigned different target fractions depending on whether the quark or the gluon is observed. We therefore use the fraction $x_A$ taken from the target by the pair, which is fixed by both outgoing momenta, so that both projections start from the same pair yield. Setting $X=x_A$ in the real-emission term and in every subtraction term of Eq.~\eqref{eq:subtracted-real-kernel}, we obtain the differential pair yield
\begin{equation}
  \frac{\mathrm dN^{qg}}{\mathrm dy_1\,\mathrm d^2\mathbf p_1\,\mathrm dy_2\,\mathrm d^2\mathbf p_2}=\Theta(1-x_p)\,\Theta(x_0-x_A)\left.\frac{\mathrm dN_{\rm sub}^{qg}}{\mathrm dy_1\,\mathrm d^2\mathbf p_1\,\mathrm dy_2\,\mathrm d^2\mathbf p_2}\right|_{X=x_A},\qquad x_0=0.01.
  \label{eq:physical-two-parton-weight}
\end{equation}
In the single-inclusive spectra, the target correlators are evaluated at $X=\min(x_g,x_0)$, i.e.\ frozen above $x_0$, while $x_g$ in the kinematics is still given by Eq.~\eqref{eq:one-body-fractions}.

In both the pair yield and the single-inclusive spectra, the PDF and the coupling are evaluated at a common scale,
\begin{equation}
  \mu^2=\begin{cases}\max\{p_T^2,\mu_{\min}^2\}, & \text{single-inclusive spectra at fixed $X$},\\ \max\{x_px_As,\mu_{\min}^2\}, & \text{pair yield at $X=x_A$},\end{cases}
  \label{eq:hard-scales}
\end{equation}
where $\mu_{\min}=1\,\mathrm{GeV}$ is the lowest tabulated scale of the NNPDF4.0MC NLO grid used in this work~\cite{Cruz-Martinez:2024cbz}.

The cuts in Eq.~\eqref{eq:physical-two-parton-weight} translate into limits on the momentum fraction $\xi$. At fixed observed momentum, the unobserved parton has $\ell^+=(1-\xi)x_B\sqrt{s}/\xi$, and its minus momentum gives the target fraction~\cite{Stasto:2014sea}
\begin{equation}
  x_A=x_g+\frac{\ell^-}{\sqrt{s}}=x_g+\frac{\xi\,\ell_T^2}{(1-\xi)\,x_Bs}.
  \label{eq:finite-hard-projected-fractions}
\end{equation}
For $0<x_B<1$ and $\ell_T>0$, the condition $x_p<1$ requires $\xi>x_B$. Since $x_A$ increases with $\xi$, the conditions $x_A<1$ and $x_A<x_0$ become the upper limits $\xi_1$ and $\xi_0$, respectively. For $x_g<1$, they read
\begin{align}
  \xi_1&=\max\left\{x_B,\frac{(1-x_g)\,x_Bs}{(1-x_g)\,x_Bs+\ell_T^2}\right\},
  \label{eq:upper-endpoint-domain}\\
  \xi_0&=\begin{cases}\max\left\{x_B,\dfrac{(x_0-x_g)\,x_Bs}{(x_0-x_g)\,x_Bs+\ell_T^2}\right\}, & x_g<x_0,\\[1.5ex] x_B, & x_g\ge x_0,\end{cases}
  \label{eq:upper-endpoint-physical}
\end{align}
where an upper limit equal to $x_B$ denotes an empty integration region. At fixed $\ell_T>0$, $x_B\le\xi_0\le\xi_1<1$.

To preserve the NLO spectra~\eqref{eq:reference-inclusive-quark} and~\eqref{eq:reference-inclusive-gluon} when the pair yield is evaluated at $X=x_A$, we define the one-parton yield for each observed parton as the NLO spectrum minus the projection of the pair yield, which is restricted to $\xi\le\xi_0$ by the cut $x_A<x_0$:
\begin{equation}
  \frac{\mathrm dN_{\rm one}^{j}}{\mathrm dy\,\mathrm d^2\mathbf p}=\frac{\mathrm dN_{\rm NLO}^{j}}{\mathrm dy\,\mathrm d^2\mathbf p}-\int\mathrm dy_{\rm unobs}\,\mathrm d^2\boldsymbol\ell\left.\frac{\mathrm dN^{qg}}{\mathrm dy_1\,\mathrm d^2\mathbf p_1\,\mathrm dy_2\,\mathrm d^2\mathbf p_2}\right|_{j\ \mathrm{observed}},\qquad j=q,g.
  \label{eq:physical-inclusive-recovery}
\end{equation}
By construction, the one-parton yield and the projected pair yield add up to the NLO spectrum.

Substituting the NLO spectra, the one-parton yield consists of three parts: $\mathrm dN_{\rm coll}^{j}$, the term $L_q^{\rm KC}$ for an observed quark, and the difference between the pair projections at $X=\min(x_g,x_0)$ and at $X=x_A$. On the common interval $x_B\le\xi\le\xi_0$, this difference is
\begin{equation}
  \int\mathrm d^2\boldsymbol\ell\int_{x_B}^{\xi_0}\frac{\mathrm d\xi}{\xi(1-\xi)}\left[\left.\frac{\mathrm dN_{\rm sub}^{qg}}{\mathrm dy_1\,\mathrm d^2\mathbf p_1\,\mathrm dy_2\,\mathrm d^2\mathbf p_2}\right|_{X=\min(x_g,x_0)}-\left.\frac{\mathrm dN_{\rm sub}^{qg}}{\mathrm dy_1\,\mathrm d^2\mathbf p_1\,\mathrm dy_2\,\mathrm d^2\mathbf p_2}\right|_{X=x_A}\right],
  \label{eq:explicit-quark-gluon-target-conversion}
\end{equation}
where the observed daughter is held fixed as in eqs.~\eqref{eq:reference-inclusive-quark} and~\eqref{eq:reference-inclusive-gluon}, and the two terms are evaluated at the respective scales of Eq.~\eqref{eq:hard-scales}. Since $\xi_0<1$ at nonzero $\ell_T$, the plus distribution reduces to an ordinary function on this interval.

On the remaining interval $\xi_0<\xi<1$, only the single-inclusive spectra contribute, through the last terms of eqs.~\eqref{eq:reference-inclusive-quark} and~\eqref{eq:reference-inclusive-gluon} with lower limit $\xi_0$; for the quark, the plus prescription is retained, including its lower-limit term. These configurations are not generated as pairs: those with $\xi_0<\xi<\xi_1$ fail the small-$x$ cut $x_A<x_0$, and those with $\xi_1<\xi<1$ violate the kinematic limit $x_A<1$. Their contribution to the NLO spectrum is therefore carried by the one-parton yield. The interval between the two limits produces no rapidity divergence: at fixed $x_g<x_0$,
\begin{equation}
  \int_{\xi_0}^{\xi_1}\frac{\mathrm d\xi}{1-\xi}=\ln\frac{1-\xi_0}{1-\xi_1}\ \xrightarrow[\ell_T\to0]{}\ \ln\frac{1-x_g}{x_0-x_g},
  \label{eq:finite-support-endpoint}
\end{equation}
which is finite, although both limits approach $\xi=1$. In the numerical evaluation, the subtraction terms are combined with the real-emission term in a single integrand before the transverse integration.

In particular, for $x_g\ge x_0$, the pair yield at $X=x_A$ vanishes, since every pair fails the cut $x_A<x_0$, and the one-parton yield~\eqref{eq:physical-inclusive-recovery} equals the full NLO spectrum. In summary, eqs.~\eqref{eq:physical-inclusive-recovery} and~\eqref{eq:physical-two-parton-weight} together define the fixed-order one- and two-parton yields used as input to the parton-shower matching in section~\ref{sec:nlo-shower-matching}. As in earlier NLO calculations in the hybrid formalism~\cite{Stasto:2013cha,Ducloue:2016shw}, the fixed-order single-inclusive spectrum can become negative at large transverse momentum, where the logarithmic corrections are large. In section~\ref{sec:nlo-shower-matching}, matching to the parton shower resums these logarithms, and the resulting spectrum remains positive over the transverse-momentum range studied in this work.

\section{Matching to the parton shower}
\label{sec:nlo-shower-matching}

\begin{figure}[htbp]
 \centering
 \includegraphics[width=1\textwidth]{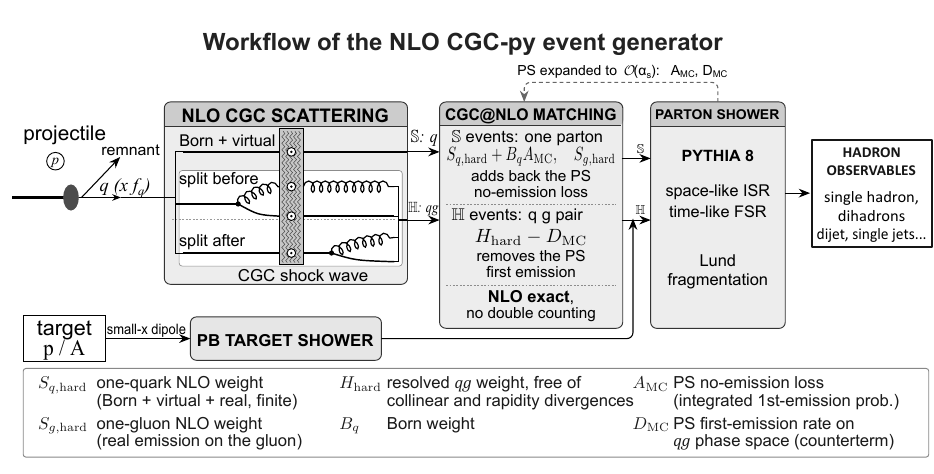}
 \caption{Workflow of the NLO CGC-py event generator for forward $p+p(A)$ collisions in the projectile-quark channel.}
 \label{fig:workflow}
\end{figure}

The fixed-order yields of section~\ref{sec:hybrid-cgc} are the input to the parton-shower matching. Figure~\ref{fig:workflow} summarizes how they enter the event generator. The projectile quark is sampled from the collinear PDF $f_q$. Following the MC@NLO matching convention, the events fall into two classes. $\mathbb S$ events start from a single quark or gluon, with weights $S_{q,\mathrm{hard}}$ and $S_{g,\mathrm{hard}}$, which contain the Born, virtual and real contributions with one observed quark and the real contribution with one observed gluon, respectively. $\mathbb H$ events start from a $qg$ pair, with weight $H_{\mathrm{hard}}$, the real emission minus its collinear and DPS subtraction terms. The three weights are defined in Eq.~\eqref{eq:fixed_order_weights}. To avoid double counting at $\mathcal O(\alpha_s)$, we add $B_qA_{\mathrm{MC}}$ to $S_{q,\mathrm{hard}}$, where $B_q$ is the Born cross section and $A_{\mathrm{MC}}$ is the probability that the shower of the Born quark emits a gluon, and subtract $D_{\mathrm{MC}}$ from $H_{\mathrm{hard}}$, where $D_{\mathrm{MC}}$ is the shower approximation to the real emission, whose integral over the emission variables is $B_qA_{\mathrm{MC}}$. Both terms are given in Eq.~\eqref{eq:mc-counterterms} and follow from the first-order expansion of the Born quark shower, as indicated by the dashed arrow. The $\mathbb H$ events undergo a backward parton-branching (PB) shower on the target side, based on the dipole gluon distribution. The one-quark and $qg$ configurations then undergo competing space-like and time-like showers in \textsc{Pythia}~8, while in the one-gluon configurations the gluon undergoes time-like evolution. All partons finally hadronize through Lund string fragmentation.

Section~\ref{subsec:fixed-order-events} defines the $\mathbb S$ and $\mathbb H$ events at fixed order. Section~\ref{subsec:matched-event-weights} describes the matching, and section~\ref{subsec:shower-hadronization} describes the parton showers and hadronization.

\subsection{\texorpdfstring{$\mathbb S$ and $\mathbb H$}{S and H} events at fixed order}
\label{subsec:fixed-order-events}
Multiplying the yields by the transverse area $S_\perp$ of Eq.~\eqref{eq:born-hard-density} gives the single-inclusive and pair cross sections
\begin{equation}
\begin{split}
  &\frac{\mathrm d\sigma^j_{\mathrm{NLO}}}{\mathrm d\Phi_B}=S_\perp\frac{\mathrm dN_{\rm NLO}^{j}}{\mathrm d\Phi_B} \equiv S_\perp\frac{\mathrm dN_{\rm NLO}^{j}}{\mathrm dy\,\mathrm d^2\mathbf p} \quad(j=q,g), \\
 &\frac{\mathrm d\sigma^{qg}}{\mathrm d\Phi_H}=S_\perp\frac{\mathrm dN^{qg}}{\mathrm d\Phi_H}\equiv S_\perp\frac{\mathrm dN^{qg}}{\mathrm dy_1\,\mathrm d^2\mathbf p_1\,\mathrm dy_2\,\mathrm d^2\mathbf p_2},
  \label{eq:mc-fixed-order-cross-sections}
  \end{split}
\end{equation}
where we introduced short-hand notation for the one- and two-parton phase-space measures. And, by Eq.~\eqref{eq:physical-inclusive-recovery}, the one-parton cross sections. Here $\mathcal M_j$ integrates over the unobserved parton at fixed kinematics of the observed parton $j$, as defined in Eq.~\eqref{eq:single-inclusive-projection}.
\begin{equation}
  \frac{\mathrm d\sigma_{\rm one}^{j}}{\mathrm d\Phi_B}=S_\perp\frac{\mathrm dN_{\rm one}^{j}}{\mathrm d\Phi_B}=\frac{\mathrm d\sigma^j_{\mathrm{NLO}}}{\mathrm d\Phi_B}-\mathcal M_j\!\left[\frac{\mathrm d\sigma^{qg}}{\mathrm d\Phi_H}\right],\qquad j=q,g.
  \label{eq:mc-hard-projection}
\end{equation}
We generate one-parton states and quark--gluon pairs with a minimum transverse momentum $p_{T,\min}$ and rapidity between $y_{\min}$ and $y_{\max}$. The cuts $\Theta_B$ for one parton and $\Theta_H$ for a pair are
\begin{align}
  \Theta_B&=\Theta(p_T-p_{T,\min})\,\Theta(y-y_{\min})\,\Theta(y_{\max}-y),\nonumber\\
  \Theta_H&=\prod_{i=1,2}\Theta(p_{iT}-p_{T,\min})\,\Theta(y_i-y_{\min})\,\Theta(y_{\max}-y_i),
  \label{eq:mc-generation-cuts}
\end{align}
where $(p_T,y)$ refers to the one-parton state and $(p_{iT},y_i)$ to the outgoing quark and gluon. With these cuts, the fixed-order weights are
\begin{equation}
  B_q=\Theta_BS_\perp\frac{\mathrm dN^q_{\mathrm{LO}}}{\mathrm d\Phi_B},\qquad H_{\mathrm{hard}}=\Theta_H\frac{\mathrm d\sigma^{qg}}{\mathrm d\Phi_H},\qquad S_{h,\mathrm{hard}}=\Theta_B\frac{\mathrm d\sigma^j_{\mathrm{NLO}}}{\mathrm d\Phi_B}-\mathcal M_h[H_{\mathrm{hard}}]\quad(j=q,g).
  \label{eq:fixed_order_weights}
\end{equation}
Here $B_q$ is the LO one-quark cross section, which multiplies the shower counterterms below. The one-parton weight $S_{j,\mathrm{hard}}$ differs from $\Theta_B\,\mathrm d\sigma_{\rm one}^j/\mathrm d\Phi_B$ of Eq.~\eqref{eq:mc-hard-projection} only in what is projected. In Eq.~\eqref{eq:mc-hard-projection}, $\mathcal M_j$ acts on the full pair cross section, whereas in $S_{j,\mathrm{hard}}$ it acts on $H_{\mathrm{hard}}$. Only pairs in which both partons pass the cut $\Theta_H$ are therefore subtracted, since only these pairs are generated as $\mathbb H$ events. Pairs in which the unobserved parton falls outside the window, for example a gluon with $p_T<p_{T,\min}$ or outside $[y_{\min},y_{\max}]$, are not generated, and their contribution stays in the one-parton weight. Every configuration is thus counted exactly once, and the one-parton and projected pair weights add up to the NLO spectrum within the one-parton cut,
\begin{equation}
  S_{j,\mathrm{hard}}+\mathcal M_j[H_{\mathrm{hard}}]=\Theta_B\frac{\mathrm d\sigma^j_{\mathrm{NLO}}}{\mathrm d\Phi_B},\qquad j=q,g.
  \label{eq:mc-weight-sum}
\end{equation}
The weights $S_{j,\mathrm{hard}}$ and $H_{\mathrm{hard}}$ define the $\mathbb S$ and $\mathbb H$ events at fixed order. In the next subsection, they are supplemented by the shower counterterms to form the matched weights.

\subsection{CGC@NLO matching}
\label{subsec:matched-event-weights}
\label{subsec:mc-counterterms}
The fixed-order cross sections already contain the complete $\mathcal O(\alpha_s)$ correction. Showering them directly would add the shower's own $\mathcal O(\alpha_s)$ emissions and count this correction twice. Following the MC@NLO method~\cite{Frixione:2002ik}, we subtract the first-order terms of the shower from the fixed-order weights, so that the shower adds only higher-order effects. We refer to this matching of the NLO hybrid CGC calculation to the parton shower as CGC@NLO matching.

To identify these terms, consider a partonic observable $O$, with values $O_B$, $O_g$ and $O_H$ on the Born quark, a single gluon and a $qg$ pair, respectively. Before primordial transverse momentum and hadronization, the shower acting on a Born quark with kinematics $\Phi_B$ gives
\begin{equation}
  \mathcal U_q[O](\Phi_B)=\bigl[1-A_{\mathrm{MC}}(\Phi_B)\bigr]O_B+\int\mathrm d\nu_{\mathrm{MC}}^{(1)}\,O_H+\mathcal O(\alpha_s^2),
  \label{eq:mc-born-shower-expansion}
\end{equation}
where $\mathrm d\nu_{\mathrm{MC}}^{(1)}$ is the rate of the first accepted emission at $\mathcal O(\alpha_s)$, and $A_{\mathrm{MC}}=\int\mathrm d\nu_{\mathrm{MC}}^{(1)}$ is the first-order emission probability. The shower thus has two first-order effects: the first-order Sudakov term removes the probability $A_{\mathrm{MC}}$ from the one-quark state, and the first emission moves it to the $qg$ phase space. Each shower history maps a Born state and the branching variables $(t,z,\varphi)$ to a $qg$ configuration. Inverting this map, including its Jacobian, turns the first emission into a differential cross section $D_{\mathrm{MC}}$ on the pair phase space,
\begin{equation}
  \int\mathrm d\Phi_B\,B_q(\Phi_B)\int\mathrm d\nu_{\mathrm{MC}}^{(1)}\,O_H=\int\mathrm d\Phi_H\,D_{\mathrm{MC}}(\Phi_H)\,O_H,
  \label{eq:mc-real-gain}
\end{equation}
with $D_{\mathrm{MC}}$ given explicitly in Eq.~\eqref{eq:mc-counterterms}.

We cancel both first-order terms by adding $B_qA_{\mathrm{MC}}$ to the one-quark weight and subtracting $D_{\mathrm{MC}}$ from the pair weight:
\begin{equation}
  \mathbb S_q=S_{q,\mathrm{hard}}+B_qA_{\mathrm{MC}},\qquad \mathbb S_g=S_{g,\mathrm{hard}},\qquad \mathbb H=H_{\mathrm{hard}}-D_{\mathrm{MC}}.
  \label{eq:mc-matched-weights}
\end{equation}
These matched weights define the three event classes of the generator, each of which is passed to the shower. $\mathbb S_q$ and $\mathbb S_g$ are the weights of events sampled on the one-parton phase space $\Phi_B$ that start from a single quark and a single gluon, respectively, and $\mathbb H$ is the weight of events sampled on the two-parton phase space $\Phi_H$ that start from a $qg$ pair. Any observable is the signed, weighted sum over the three classes. Only $\mathbb S_q$ receives a Sudakov compensation, since the one-gluon and pair cross sections start at $\mathcal O(\alpha_s)$ and their showers contribute only at $\mathcal O(\alpha_s^2)$. All matched weights are finite: the fixed-order yields are free of collinear and rapidity divergences by construction, and $A_{\mathrm{MC}}$ and $D_{\mathrm{MC}}$ are finite because the shower stops at $Q_I$ for ISR and at $Q_F$ for FSR. Since $D_{\mathrm{MC}}$ integrated over the emission variables equals $B_qA_{\mathrm{MC}}$, the dependence on these cutoffs cancels at $\mathcal O(\alpha_s)$.

The generation cuts act differently on the two pair terms. The pair cut $\Theta_H$ acts on the fixed-order pair cross section, whereas each history in $D_{\mathrm{MC}}$ is subject to the Born cut $\Theta_B$ on its reconstructed parent and to the shower acceptance~\cite{Frederix:2011ig,Frederix:2012ps}. The shower can therefore produce pairs with $\Theta_H=0$ from Born states with $\Theta_B=1$; for these pairs, Eq.~\eqref{eq:mc-matched-weights} gives $\mathbb H=-D_{\mathrm{MC}}$.

To verify the cancellation, we apply the shower expansion~\eqref{eq:mc-born-shower-expansion} to the matched weights~\eqref{eq:mc-matched-weights} and keep terms through $\mathcal O(\alpha_s)$:
\begin{equation}
  \begin{split}
  \sigma_{\mathrm{NLO+PS}}[O]={}&\int\mathrm d\Phi_B\,\mathbb S_q\left[(1-A_{\mathrm{MC}})\,O_B+\int\mathrm d\nu_{\mathrm{MC}}^{(1)}\,O_H\right]+\int\mathrm d\Phi_B\,\mathbb S_g\,O_g+\int\mathrm d\Phi_H\,\mathbb H\,O_H+\mathcal O(\alpha_s^2)\\
  ={}&\int\mathrm d\Phi_B\,S_{q,\mathrm{hard}}\,O_B+\int\mathrm d\Phi_B\,S_{g,\mathrm{hard}}\,O_g+\int\mathrm d\Phi_H\,H_{\mathrm{hard}}\,O_H\\
  &+\int\mathrm d\Phi_B\,\bigl[\underbrace{B_qA_{\mathrm{MC}}}_{\text{matching}}-\underbrace{B_qA_{\mathrm{MC}}}_{\text{first-order Sudakov term}}\bigr]O_B\\
  &+\int\mathrm d\Phi_H\,\bigl[\underbrace{D_{\mathrm{MC}}}_{\text{first emission}}-\underbrace{D_{\mathrm{MC}}}_{\text{matching}}\bigr]O_H+\mathcal O(\alpha_s^2).
  \end{split}
  \label{eq:mc-first-order-cancellation}
\end{equation}
In the second step, we used $\mathbb S_q=B_q+\mathcal O(\alpha_s)$, so that the shower terms $A_{\mathrm{MC}}$ and $\mathrm d\nu_{\mathrm{MC}}^{(1)}$ multiply $B_q$ at this order, and Eq.~\eqref{eq:mc-real-gain} to write the first emission as $\int\mathrm d\Phi_H\,D_{\mathrm{MC}}\,O_H$. Products such as $B_qA_{\mathrm{MC}}^2$ are of $\mathcal O(\alpha_s^2)$ and are dropped. Each shower term cancels its matching counterterm, and the fixed-order result is recovered at $\mathcal O(\alpha_s)$.

For the single-inclusive spectrum of parton $h$, the observable on a $qg$ state depends only on the observed daughter, so the pair contribution projects to $\mathcal M_j[H_{\mathrm{hard}}]$ where $\mathcal M_j$ is the projection of Eq.~\eqref{eq:single-inclusive-projection} that integrates over the unobserved parton at fixed momentum of parton $j$. With Eq.~\eqref{eq:fixed_order_weights}, we obtain
\begin{equation}
  \frac{\mathrm d\sigma^j_{\mathrm{NLO+PS}}}{\mathrm d\Phi_B}=S_{j,\mathrm{hard}}+\mathcal M_j[H_{\mathrm{hard}}]+\mathcal O(\alpha_s^2)=\Theta_B\frac{\mathrm d\sigma^j_{\mathrm{NLO}}}{\mathrm d\Phi_B}+\mathcal O(\alpha_s^2),\qquad j=q,g.
  \label{eq:mc-single-inclusive-check}
\end{equation}
The matched events therefore reproduce the NLO single-inclusive parton spectrum inside the kinematic window $\Theta_B$ of Eq.~\eqref{eq:mc-generation-cuts}, so single-inclusive spectra are obtained at NLO+PS accuracy. For dihadron and dijet correlations, the resolved pair first appears at $\mathcal O(\alpha_s)$, so these observables are described at LO+PS accuracy.

When the Born quark is showered, its first emission produces a $qg$ state through either projectile initial-state radiation (ISR) or final-state radiation (FSR); we label the two histories by $a=I,F$. A branching is described by the squared evolution scale $t$, the momentum fraction $z_a$ retained by the quark, and the azimuth $\varphi$ of the emission. For ISR, the shower first selects a valence or sea component $c$ of the projectile quark. The first-order emission rates are~\cite{Bierlich:2022pfr}
\begin{align}
  \mathrm d\nu_{I,c}&=\frac{\mathrm dt}{t}\,\frac{\mathrm d\varphi}{2\pi}\,\mathrm dz_I\,\frac{\alpha_s^I(t)}{2\pi}\,C_FP_{qq}(z_I)\,\frac{f_q^{(c)}(x_B/z_I,t)}{z_If_q^{(c)}(x_B,t)}\,\chi_{I,c},\nonumber\\
  \mathrm d\nu_F&=\frac{\mathrm dt}{t}\,\frac{\mathrm d\varphi}{2\pi}\,\mathrm dz_F\,\frac{\alpha_s^F(t)}{2\pi}\,C_FP_{qq}(z_F)\,\chi_F,
  \label{eq:mc-first-rates}
\end{align}
where $P_{qq}(z)=(1+z^2)/(1-z)$ with $C_F$ factored out, and $f_q^{(c)}$ is the PDF of component $c$. The acceptance factors $\chi_{I,c}$ and $\chi_F$ impose the recoil and phase-space constraints of the shower. For ISR, $\chi_{I,c}$ also contains the veto weights of the shower, and the PDF ratio is evaluated with the shower's own prescription.\footnote{We use the default settings of \textsc{Pythia}~8, except that the ISR evolution stops at $Q_I=2.5\,\mathrm{GeV}$ and the low-$p_T$ regularization of the space-like shower is switched off. The ISR rates are then given by Eq.~\eqref{eq:mc-first-rates} without further modification, and the dependence on the cutoffs cancels at $\mathcal O(\alpha_s)$.}

From these rates, we compute the integrated emission probability and the local counterterm,
\begin{align}
  A_{\mathrm{MC}}(\Phi_B)&=\sum_{a=I,F}\int_{\text{accepted branchings}}\mathrm d\nu_a,\nonumber\\
  D_{\mathrm{MC}}(\Phi_H)&=\sum_{a}\frac{B_q(\Phi_B^a)}{J_a}\left.\frac{\mathrm d\nu_a}{\mathrm dt\,\mathrm dz_a\,\mathrm d\varphi}\right|_{(\Phi_B^a,t_a,z_a,\varphi_a)},\qquad J_a=\left|\frac{\mathrm d\Phi_H}{\mathrm d\Phi_B\,\mathrm dt\,\mathrm dz_a\,\mathrm d\varphi}\right|.
  \label{eq:mc-counterterms}
\end{align}
In $A_{\mathrm{MC}}$, the integral for history $a$ runs over the accepted branchings with $Q_a^2<t<Q_{\mathrm{start}}^2=p_T^2$, where $Q_a=Q_I$ for ISR and $Q_F$ for FSR; the ISR part uses the sampled component $c$. $D_{\mathrm{MC}}$ is $B_q$ times the same rate, written as a differential cross section on the pair phase space. For each history $a$ that can produce a given pair $\Phi_H$, we reconstruct the Born state and branching variables $(\Phi_B^a,t_a,z_a,\varphi_a)$, divide by the Jacobian $J_a$ of the map, and weight ISR contributions by the probability of selecting the component $c$.

The reconstruction inverts the recoil map of each history. Both maps give the Born quark the transverse momentum $\mathbf q$ of the pair. The ISR map fixes $p_B^-=p_q^-+p_g^-$, while the FSR map fixes $p_B^+=p_q^++p_g^+$ and uses a lightlike recoiler on the target side. Accepted ISR histories also require the transverse momentum of the emitted gluon with respect to the beam axis to satisfy $Q_I\le p_{T,g}\le Q_{\mathrm{start}}$.

We sample $-D_{\mathrm{MC}}$ directly in the region $\Theta_H=0$, using independently scrambled Sobol sequences with stratified sampling in transverse momentum. Correspondingly, $A_{\mathrm{MC}}$ includes all accepted Born branchings, whether the resulting pairs pass the pair cut or not. In all classes, events are selected for showering in proportion to the absolute values of their weights, and their signs are retained.

The one-parton weights are sampled as follows. Both subtractions use the projections $\mathcal M_q$ and $\mathcal M_g$ of Eq.~\eqref{eq:single-inclusive-projection}, which integrate over the momentum of the unobserved parton at fixed momentum of the observed quark or gluon, respectively. For the one-quark $\mathbb S$ events, we sample $\Theta_B\,\mathrm d\sigma^q_{\mathrm{NLO}}/\mathrm d\Phi_B+B_qA_{\mathrm{MC}}$ on the one-parton phase space. The subtraction $-\mathcal M_q[\Theta_H\,\mathrm d\sigma^{qg}/\mathrm d\Phi_H]$ is realized by Monte Carlo sampling. Each pair with $\Theta_H=1$ also yields a one-quark event at the quark kinematics, with the gluon discarded and the sign of the weight reversed, and this event is showered and fragmented like the other one-quark events. Together, the two contributions give $\mathbb S_q$ of Eq.~\eqref{eq:mc-matched-weights}. For the one-gluon $\mathbb S$ events, the projection $\mathcal M_g$ is instead performed numerically. At fixed gluon kinematics, we integrate the pair cross section over the unobserved quark within the pair cuts, and shower the gluon with the weight $\mathbb S_g=\Theta_B\,\mathrm d\sigma^g_{\mathrm{NLO}}/\mathrm d\Phi_B-\mathcal M_g[\Theta_H\,\mathrm d\sigma^{qg}/\mathrm d\Phi_H]$.

Finally, we compare the Sudakov logarithms generated by the shower in $B_qA_{\mathrm{MC}}$ with those in the one-quark hard coefficient. We use an idealized limit with fixed coupling, unit PDF ratio, and the range $0<z_a<1-\sqrt t/Q$, where $Q$ is the hard scale. In the actual shower, $z_a$ is also bounded from below, e.g.\ $z_I>x_B$ for ISR, which changes only the coefficient of the single logarithm. In this limit, the $z$ integral of the splitting function is
\begin{equation}
  \int_0^{1-\sqrt t/Q}\mathrm dz\,P_{qq}(z)=\int_0^{1-\sqrt t/Q}\mathrm dz\left[\frac{2}{1-z}-(1+z)\right]=\ln\frac{Q^2}{t}-\frac{3}{2}+\mathcal O\bigl(\sqrt t/Q\bigr),
\end{equation}
where the soft singularity $2/(1-z)$ gives the logarithm and the regular part $-(1+z)$ the constant. Integrating over $t$ and summing the two histories gives
\begin{equation}
  A_{\log}=\frac{\alpha_sC_F}{2\pi}\sum_{a=I,F}\int_{Q_a^2}^{Q^2}\frac{\mathrm dt}{t}\left[\ln\frac{Q^2}{t}-\frac{3}{2}\right]=\frac{\alpha_sC_F}{2\pi}\sum_{a=I,F}\left[\frac{1}{2}\ln^2\frac{Q^2}{Q_a^2}-\frac{3}{2}\ln\frac{Q^2}{Q_a^2}\right],
  \label{eq:mc-shower-logarithms}
\end{equation}
i.e.\ a double logarithm from the soft region and a single logarithm from the regular part.

To isolate the corresponding logarithms in the one-quark hard coefficient, we set the hard scale to $Q=p_T$. The double logarithm comes from the kinematical-constraint term $L_q^{\mathrm{KC}}$ of Eq.~\eqref{eq:finite-kinematical-constraint}: adding and subtracting the integral over the disk $\ell_T<\Lambda$ in one of the two copies of its first transverse integral separates 
\begin{equation}
  -2\,\frac{\alpha_sC_F}{2\pi}\,B_q\int_{\Lambda^2}^{p_T^2}\frac{\mathrm d\ell_T^2}{\ell_T^2}\ln\frac{p_T^2}{\ell_T^2}=-\frac{\alpha_sC_F}{2\pi}\,B_q\ln^2\frac{p_T^2}{\Lambda^2},
  \label{eq:mc-hard-double-logarithm}
\end{equation}
with the compensating term kept in the remainder of $L_q^{\mathrm{KC}}$. The single logarithm comes from the virtual correction together with the $z\to1$ endpoint terms of the integrated initial- and final-state subtraction terms,
\begin{equation}
  \frac{\alpha_sC_F}{2\pi}\,B_q\left[3\ln\frac{p_T^2}{\mu_B^2}-\frac{3}{2}\ln\frac{\mu_0^2}{\mu_B^2}-\frac{3}{2}\ln\frac{\Lambda^2}{\mu_B^2}\right]=\frac{\alpha_sC_F}{2\pi}\,B_q\left[3\ln\frac{p_T^2}{\Lambda^2}+\frac{3}{2}\ln\frac{\Lambda^2}{\mu_0^2}\right],
  \label{eq:mc-hard-single-logarithm}
\end{equation}
where the dependence on the one-parton scale $\mu_B$ of Eq.~\eqref{eq:hard-scales} cancels. All other terms, including the constant $\frac{3}{2}\ln(\Lambda^2/\mu_0^2)$ and the collinear convolutions, stay in the hard coefficient. The logarithms isolated in this way are
\begin{equation}
  \delta S_{q,\log}=\frac{\alpha_sC_F}{2\pi}\,B_q\left[-\ln^2\frac{p_T^2}{\Lambda^2}+3\ln\frac{p_T^2}{\Lambda^2}\right].
  \label{eq:mc-hard-logarithms}
\end{equation}

For $Q_I=Q_F=\Lambda$ and a common $C_F$ in the hard coefficient and the shower, Eq.~\eqref{eq:mc-shower-logarithms} gives $A_{\log}=\frac{\alpha_sC_F}{2\pi}\bigl[\ln^2(p_T^2/\Lambda^2)-3\ln(p_T^2/\Lambda^2)\bigr]$, so that the shower term cancels the isolated logarithms in the matched one-quark weight,
\begin{equation}
  \delta S_{q,\log}+B_qA_{\log}=0.
  \label{eq:mc-log-cancellation}
\end{equation}
This cancellation explains the negative fixed-order spectrum noted at the end of section~\ref{sec:hybrid-cgc}. In the fixed-order calculation, the hard coefficient contains the Born term together with $\delta S_{q,\log}$, i.e.\ the truncated form $B_q(1-A_{\log})$. When $A_{\log}>1$, at large $p_T/\Lambda$ where the negative double logarithm dominates, the one-quark coefficient, and with it the NLO spectrum, becomes negative. In the matched one-quark weight $\mathbb S_q$, these logarithms are removed by $B_qA_{\mathrm{MC}}$, so $\mathbb S_q$ no longer contains the large negative double logarithm. The logarithms are instead generated by the shower, which applies to the Born quark the Sudakov factor $\exp(-A_{\log})$. This factor is the no-emission probability: it lies between $0$ and $1$ for any $A_{\log}$, and its first-order expansion reproduces $\delta S_{q,\log}$. The matched result therefore takes the form $B_q\exp(-A_{\log})$, which stays positive, plus the emissions it produces, which carry the corresponding positive weight on the $qg$ phase space, instead of $B_q(1-A_{\log})$. 

For the actual cutoffs $Q_I$ and $Q_F$, which differ from $\Lambda$, the matched weight retains the finite difference $B_q(A_{\mathrm{MC}}-A_{\log})$, and the fixed-order result is still recovered at $\mathcal O(\alpha_s)$, as shown in Eq.~\eqref{eq:mc-first-order-cancellation}.

\subsection{Parton showers and hadronization}
\label{subsec:shower-hadronization}
The three event classes of figure~\ref{fig:workflow} are evolved as follows. In one-quark $\mathbb S$ events, projectile ISR and FSR from the Born quark compete in a single shower ordered in transverse momentum. The first accepted branching uses the recoil maps inverted in section~\ref{subsec:mc-counterterms}, and states without any accepted emission go directly to hadronization. In one-gluon $\mathbb S$ events, the gluon undergoes time-like evolution. In $\mathbb H$ events, both inside ($\Theta_H=1$) and outside ($\Theta_H=0$) the pair cut, the target-side PB evolution and the common recoil of Eq.~\eqref{eq:target-pb-pair-recoil} are applied first, followed by the competing projectile ISR and FSR.

In $\mathbb H$ events, radiation from the target side is generated by a backward PB shower~\cite{CASCADE:2021bxe}, which reconstructs the small-$x$ gluon cascade emitted before the gluon enters the hard $qA\to qg$ scattering. In the quark channel, the relevant target distribution is the dipole gluon distribution $\mathcal F_{qg}^{(1)}$~\cite{Dominguez:2011wm}. Its dependence on the scale $t$ is given by a Sudakov factor~\cite{Nadolsky:1999kb,Marquet:2009ca,Xiao:2017yya},
\begin{align}
  \mathcal F_{qg}^{(1)}(X,k;t)&=\mathcal F_{qg}^{(1)}(X,k;Q_s^2)\,\exp\bigl[-S_{\mathrm{TMD}}(X,t)\bigr],\nonumber\\
  S_{\mathrm{TMD}}(X,t)&=\frac{C_A}{2\pi}\int_{Q_s^2(X)}^{t}\frac{\mathrm d\mu^2}{\mu^2}\,\alpha_s(\mu^2)\left[\ln\frac{t}{\mu^2}-2\beta_0\right],
  \label{eq:target-pb-tmd}
\end{align}
with one-loop running coupling and $\beta_0=(11C_A-2N_f)/(12N_c)$. We model the nonperturbative transverse-momentum dependence by the dipole distribution at the saturation scale and include only the perturbative Sudakov factor. Since the backward evolution increases the momentum fraction of the parent, the distribution is also needed at large $X$: for $X>x_0$, the dipole is frozen at $x_0$, and the distribution is multiplied by $[(1-X)/(1-x_0)]^4$ to account for the large-$X$ suppression~\cite{Kharzeev:2001gp,Kharzeev:2004bw}.

The backward evolution follows the standard PB algorithm~\cite{CASCADE:2021bxe}, as implemented in Ref.~\cite{Duan:2026jrk}. It starts from the state $(X,\mathbf k)=(x_A,\mathbf q)$ of the hard pair at the scale $x_px_As$. A branching at the scale $t$, with splitting fraction $\zeta$ and azimuth $\varphi$, emits a parton with transverse momentum $\mathbf k_{\rm em}=(1-\zeta)\sqrt t\,(\cos\varphi,\sin\varphi)$ and reconstructs the parent with momentum fraction $X'=X/\zeta$ and transverse momentum $\mathbf k'=\mathbf k+\mathbf k_{\rm em}$. The accepted rate is
\begin{equation}
  \mathrm d\nu_{\mathrm{PB}}=\frac{|\mathrm dt|}{t}\,\frac{\mathrm d\varphi}{2\pi}\,\mathrm d\zeta\,\frac{\alpha_s(t)}{2\pi}\,P_{gg}^{(R)}(\zeta)\,\frac{\mathcal F_{qg}^{(1)}(X',k';Q_s^2)}{\mathcal F_{qg}^{(1)}(X,k;Q_s^2)}\,e^{S_{\mathrm{TMD}}(X,t)-S_{\mathrm{TMD}}(X',t)}\,\chi_{\mathrm{PB}},
  \label{eq:target-pb-rate}
\end{equation}
where $P_{gg}^{(R)}$ is the real-emission gluon splitting function. The acceptance $\chi_{\mathrm{PB}}$ requires $X'<1$, emission into the target hemisphere, an emitted transverse momentum between $Q_I$ and the hard starting scale, and four-momentum conservation. Successive emissions are generated with the Sudakov factor built from this rate, down to $\sqrt t=Q_I$. The accumulated recoil is then applied to the $qg$ pair as a whole, by a common boost of both partons that preserves the longitudinal momentum and the invariant mass of the pair,
\begin{equation}
  \mathbf q'=\mathbf q-\sum_j\mathbf k_{{\rm em},j},\qquad p_q'^{\,z}+p_g'^{\,z}=p_q^z+p_g^z,\qquad M'^2_{qg}=M^2_{qg}.
  \label{eq:target-pb-pair-recoil}
\end{equation}

Before the shower evolution, we close the color lines of each hard parton with auxiliary endpoints. A hard quark is connected to an antiquark endpoint of the same flavor, and a hard gluon to a $u$ and a $\bar u$ endpoint. The endpoints have mass $0.33\,\mathrm{GeV}$ and an initial momentum of $0.01\,\mathrm{GeV}$, directed along the hard quark and opposite to the hard gluon, respectively. In $\mathbb H$ events, the quark and the gluon thus start on separate strings.

We use the space-like and time-like branching routines of \textsc{Pythia}~8~\cite{Bierlich:2022pfr}. Since the target is described by the CGC rather than by an incoming parton, a colorless on-shell auxiliary leg defines the second incoming direction, and the momentum transferred from the target is included in the four-momentum balance. When ISR and FSR compete, the candidate with the larger evolution scale is tested first. The shower starts at $p_T^2$ for one-parton states and at $x_px_As$ for pairs. Projectile ISR, the target PB evolution and the time-like showers of partons emitted in ISR share the cutoff $Q_I$; the latter showers start from the scale at which the parton was emitted. The time-like showers of the hard partons stop at \textsc{Pythia}~8's default number. Since we make no comparison with experimental data in this work, we do not tune these parameters, and take $Q_I=2.5\,\mathrm{GeV}$ from Ref.~\cite{Duan:2026jrk}.

In the projectile ISR recoil map, an incoming parton $a$ is replaced by its parent $a'$, which emits an on-shell parton $k_{\mathrm{em}}$. The total momentum $P_{\mathrm h}$ of the hard final-state partons becomes
\begin{equation}
  P_{\mathrm h}'=P_{\mathrm h}+a'-a-k_{\mathrm{em}},\qquad (P_{\mathrm h}')^2=P_{\mathrm h}^2,
  \label{eq:mc-projectile-recoil}
\end{equation}
and the recoil is shared among the hard partons at fixed plus-momentum fractions, $p_i'^{\,+}=(p_i^+/P_{\mathrm h}^+)P_{\mathrm h}'^{\,+}$ and $\mathbf p'_{iT}=\mathbf p_{iT}-(p_i^+/P_{\mathrm h}^+)\mathbf k_{\rm em}$, with the minus components fixed by the on-shell condition. In a time-like branching, the radiator $p$ and its recoiler $r$ are updated together, $p+r=p_1'+p_2'+r'$. For FSR from the Born quark, the recoiler is on the target side; in one-gluon events, the gluon shower recoils against the color endpoints introduced above; and in $\mathbb H$ events, either hard parton can act as the recoiler of the other.

After the shower evolution, the projectile in $\mathbb H$ events receives a primordial transverse momentum with independent Gaussian components of width $0.4\,\mathrm{GeV}$. Its recoil is shared among the shower partons. The resulting color-singlet strings are fragmented with the Lund string model of \textsc{Pythia}~8, without color reconnection, and unstable hadrons are then decayed. The final-state hadrons enter the single-hadron and dihadron distributions with their signed matched event weights. Jet observables can be obtained from the same events by clustering the hadrons.

\section{Numerical results}
\label{sec:numerical_results}
\subsection{Dipole input}
\label{subsec:dipole-input}
The collinear and rapidity divergences are removed in section~\ref{sec:hybrid-cgc}, and the Monte Carlo counterterms of section~\ref{sec:nlo-shower-matching} are finite, so all matched weights can be evaluated numerically. We reduce the coordinate-space integrals to radial Hankel transforms of azimuthal harmonics, following the Filon--Hankel method for multi-Wilson-line correlators~\cite{Duan:2026yrk}. For the numerical study, we use a dipole whose momentum-space transform is analytic and falls as a power at large transverse momentum. The Golec-Biernat--W\"usthoff parametrization~\cite{Golec-Biernat:1998zce} is Gaussian in $r$ and therefore falls exponentially at large $k$, unlike the perturbative tail $\widetilde S_F\propto Q_s^2/k^4$ expected from single-gluon exchange. We therefore take
\begin{equation}
  S_F(r,X)=Q_s(X)\,r\,K_1\bigl(Q_s(X)\,r\bigr),\qquad \widetilde S_F(k,X)=\frac{1}{\pi}\,\frac{Q_s^2(X)}{\bigl[k^2+Q_s^2(X)\bigr]^2},
  \label{eq:results-mgbw}
\end{equation}
where the transform follows the convention of Eq.~\eqref{eq:dipole-fourier-transform}. At large $k$, $\widetilde S_F\simeq Q_s^2/(\pi k^4)$. The adjoint dipole is $S_A=S_F^2$ in the large-$N_c$ limit.

For the dependence on the target momentum fraction, we use the parametrization $Q_s^2(X)=Q_0^2(x_c/X)^\lambda$, with $x_c=3.04\times10^{-4}$ and $\lambda=0.288$~\cite{Stasto:2018rci}, frozen at $X=x_0$ as described in section~\ref{subsec:finite-hard-weights}. This simple form is sufficient for the proof-of-principle study presented here, whose aim is to demonstrate the matching rather than to make precise phenomenological predictions. For the proton target, we use $Q_0^2=1\,\mathrm{GeV}^2$ and $S_\perp=24\,\mathrm{mb}$, and for the lead target $Q_0^2=3.2\,\mathrm{GeV}^2$ and $S_\perp=1926\,\mathrm{mb}$. The ratio of the two values of $Q_0^2$ and the transverse areas follow our previous global analysis of forward-hadron nuclear modification factors and coherent $J/\psi$ photoproduction data with a physics-informed neural network, which gave $Q_{s0,\mathrm{Pb}}^2/Q_{s0,p}^2=3.17^{+0.17}_{-0.10}$ at $x_0=0.01$~\cite{Dai:2026nzp,Dai:2026rgl}. In future work, we will replace this parametrization by the dipole amplitudes extracted in that analysis.

\subsection{Matched single-inclusive and dihadron spectra}
\label{subsec:results-spectra}
We consider charged hadrons with pseudorapidity $2.6<\eta_h<4.0$ at $\sqrt{s_{NN}}=5.36$~TeV. The single-inclusive spectrum is shown for $1<p_{T,h}<6$~GeV. For the dihadron observable, the trigger hadron has $2\le p_{T,\mathrm{trig}}<6$~GeV and the associated hadron $1<p_{T,\mathrm{assoc}}<2$~GeV. We characterize the azimuthal correlation by the coincidence probability, i.e.\ the associated-hadron yield per trigger per unit azimuthal separation,
\begin{equation}
  \mathrm{CP}(\Delta\phi)=\frac{1}{N_{\mathrm{trig}}}\frac{\mathrm dN^{\mathrm{pair}}}{\mathrm d\Delta\phi},
  \label{eq:results-cp}
\end{equation}
where $N_{\mathrm{trig}}$ is the number of triggered charged hadrons and $N^{\mathrm{pair}}$ the number of correlator pairs between the trigger and the associated charged hadrons. Any normalization common to the two yields, such as $S_\perp$, cancels in the ratio. For each value of $Q_0^2$ shown below, we generate $10^7$ hard events.

\begin{figure}[htbp]
  \centering
  \includegraphics[width=1\textwidth]{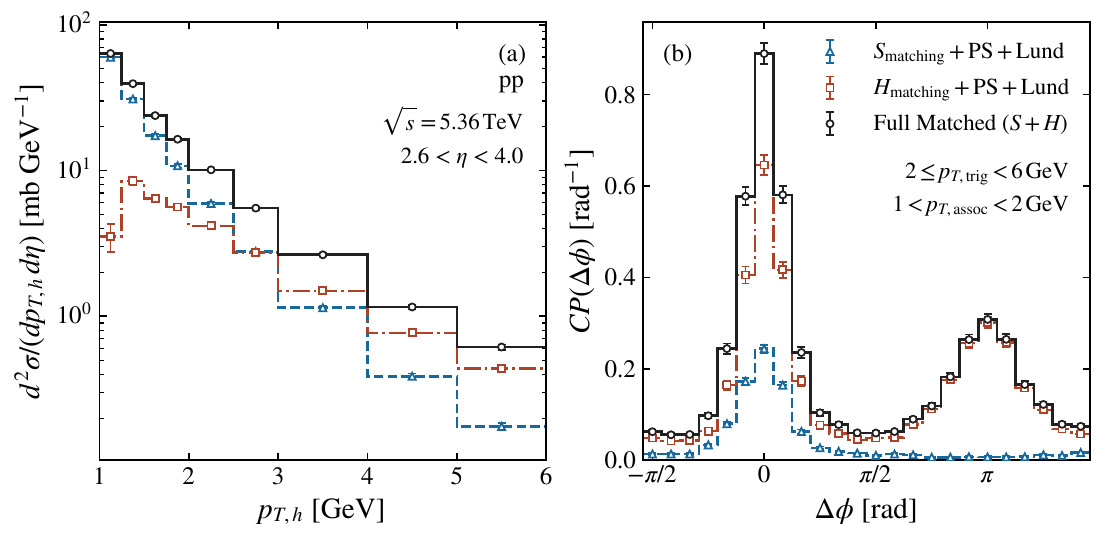}
  \caption{Matched $\mathbb S$- and $\mathbb H$-event contributions and their sum for $p+p$ collisions at $\sqrt{s}=5.36$~TeV ($Q_0^2=1\,\mathrm{GeV}^2$), for charged hadrons with $2.6<\eta_h<4.0$. Left: single-inclusive spectrum. Right: dihadron coincidence probability $\mathrm{CP}(\Delta\phi)$ for trigger hadrons with $2\le p_{T,\mathrm{trig}}<6$~GeV and associated hadrons with $1<p_{T,\mathrm{assoc}}<2$~GeV. Each contribution includes its matched weight, parton shower and Lund hadronization. Both contributions to $\mathrm{CP}(\Delta\phi)$ are normalized to the total trigger yield.}
  \label{fig:results-matched-components}
\end{figure}

Figure~\ref{fig:results-matched-components} shows the matched $\mathbb S$ and $\mathbb H$ contributions and their sum for $Q_0^2=1\,\mathrm{GeV}^2$. This decomposition is not an observable by itself, since it depends on the matching. The one-parton weights contain the subtraction $-\mathcal M_h[\Theta_H\,\mathrm d\sigma^{qg}/\mathrm d\Phi_H]$, and the pair weight contains the counterterm $-D_{\mathrm{MC}}$, both of which change with the generation cuts and the shower cutoffs. Only the sum is a physical prediction. In the single-inclusive spectrum, the $\mathbb S$ contribution dominates below $3$~GeV, while the $\mathbb H$ contribution is larger at higher $p_{T,h}$. In the lowest $p_{T,h}$ bin, the $\mathbb H$ contribution is smaller than in the next bin. This dip comes from pairs outside the two-parton generation cut ($\Theta_H=0$), which enter the $\mathbb H$ sample with the negative weight $-D_{\mathrm{MC}}$ of Eq.~\eqref{eq:mc-matched-weights}. After showering and hadronization, this negative contribution is largest in magnitude at the lowest $p_{T,h}$.

In the dihadron correlation, the $\mathbb S$ pair yield is concentrated near $\Delta\phi=0$, as expected from collinear radiation and fragmentation of a single parton, and is negligible in the back-to-back region. The $\mathbb H$ contribution is larger than the $\mathbb S$ contribution already at $\Delta\phi=0$, and accounts for about $98\%$ of the signed pair yield in the bins centered at $\Delta\phi=\pi$. The away-side peak is therefore generated by the resolved $qg$ pair, whose partons can carry nearly opposite transverse momenta before showering, and is broadened by the subsequent shower evolution.

\begin{figure}[htbp]
  \centering
  \includegraphics[width=1\textwidth]{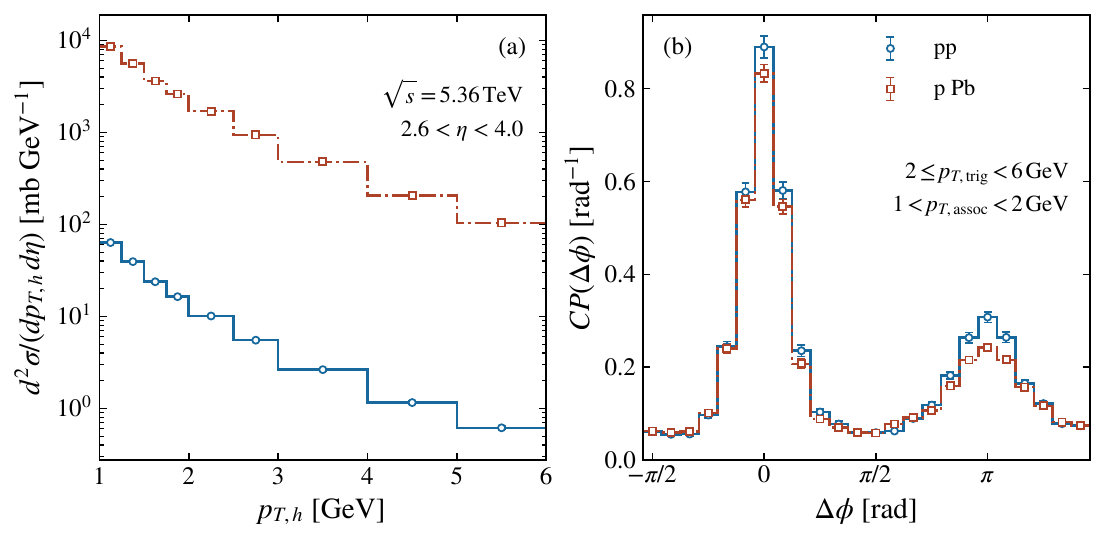}
  \caption{Matched results for $p+p$ ($Q_0^2=1\,\mathrm{GeV}^2$, $S_\perp=24\,\mathrm{mb}$) and $p+\mathrm{Pb}$ ($Q_0^2=3.2\,\mathrm{GeV}^2$, $S_\perp=1926\,\mathrm{mb}$) collisions at $\sqrt{s_{NN}}=5.36$~TeV, for charged hadrons with $2.6<\eta_h<4.0$. The values of $S_\perp$ are taken from Refs.~\cite{Dai:2026nzp,Dai:2026rgl}. Left: single-inclusive spectrum. Right: dihadron coincidence probability $\mathrm{CP}(\Delta\phi)$ for trigger hadrons with $2\le p_{T,\mathrm{trig}}<6$~GeV and associated hadrons with $1<p_{T,\mathrm{assoc}}<2$~GeV, which is independent of $S_\perp$.}
  \label{fig:results-matched-scales}
\end{figure}

Figure~\ref{fig:results-matched-scales} compares $p+p$ and $p+\mathrm{Pb}$ collisions with the dipole parameters of section~\ref{subsec:dipole-input}. The larger saturation scale of the lead target hardens the single-inclusive spectrum, since it shifts the turnover of $\widetilde S_F(k,X)$ to larger transverse momenta. For $k\gg Q_s$, $\widetilde S_F\simeq Q_s^2/(\pi k^4)$, so that only the normalization, and not the shape, depends on $Q_s$. In the dihadron correlation, the away-side coincidence probability is suppressed in $p+\mathrm{Pb}$ relatice to the p+p. Such a suppression of the away-side peak in collisions with nuclei is a characteristic signature of gluon saturation~\cite{Marquet:2007vb,Albacete:2010pg,Lappi:2012nh}, and has been observed in forward dihadron measurements at RHIC~\cite{Braidot:2010ig,PHENIX:2011puq,STAR:2021fgw}. Two effects contribute to the suppression. First, multiple scattering off the denser target broadens the transverse-momentum imbalance of the hard pair and moves pairs away from $\Delta\phi=\pi$. Second, the coincidence probability is a yield per trigger, and the trigger cross section grows faster with $Q_s$ than the pair cross section. Both effects are controlled by how the probed transverse momenta compare with $Q_s$. The size of the suppression therefore depends on this ratio, and not only on the target momentum fraction $x_A$. For example, Ref.~\cite{Caucal:2025zkl} predicts, in the CGC with Sudakov resummation, a weaker away-side suppression for forward dipion production in the FoCal kinematics at the LHC than in the STAR kinematics at RHIC, despite the smaller target momentum fractions probed at the LHC. The authors attribute this to the smaller fragmentation fractions at FoCal, which select larger partonic transverse momenta and hence a larger ratio of the target gluon transverse momentum to $Q_s$. Finally, the present calculation includes only the quark-initiated channel. In gluon-initiated channels such as $g\to gg$, both outgoing partons scatter in the adjoint representation, whose effective saturation scale is larger by the factor $C_A/C_F=9/4$, so that these channels are more sensitive to saturation. Since gluon-initiated processes are not negligible in this forward kinematics, they may change the size of the suppression.

\subsection{Away-side dihadron correlations and iTMD calculations}
\label{subsec:results-itmd}
\begin{figure}[htbp]
  \centering
  \includegraphics[width=0.8\textwidth]{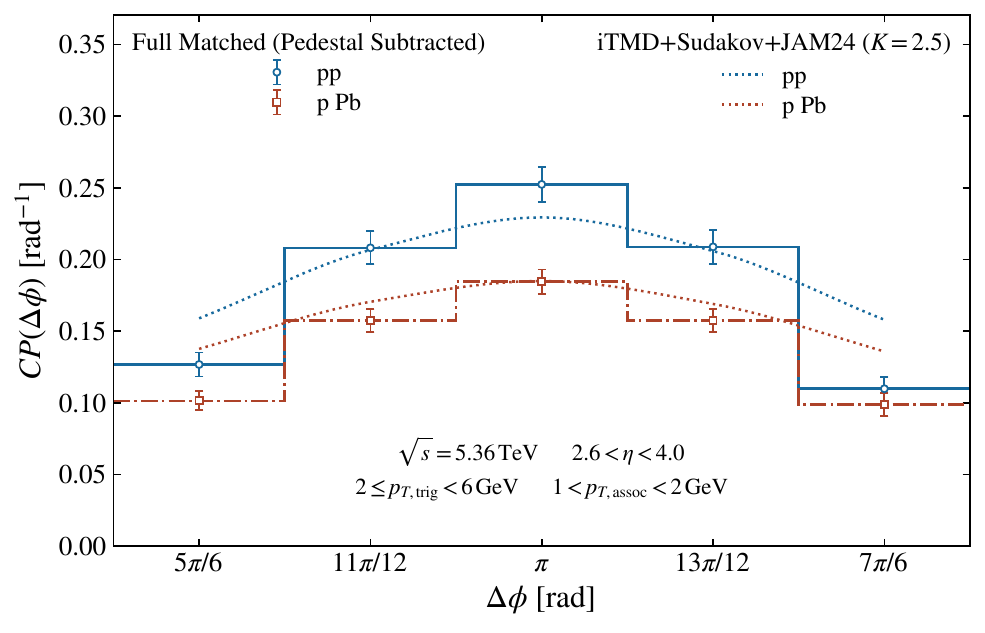}
  \caption{Away-side coincidence probability in $p+p$ ($Q_0^2=1\,\mathrm{GeV}^2$) and $p+\mathrm{Pb}$ ($Q_0^2=3.2\,\mathrm{GeV}^2$) collisions at $\sqrt{s_{NN}}=5.36$~TeV, for charged hadrons with $2.6<\eta_h<4.0$, trigger hadrons with $2\le p_{T,\mathrm{trig}}<6$~GeV and associated hadrons with $1<p_{T,\mathrm{assoc}}<2$~GeV. Histograms: matched results in $15^\circ$ bins, with a constant pedestal subtracted. Dotted curves: iTMD results in the quark channel with Sudakov resummation and JAM24 fragmentation functions, multiplied by $2.5$.}
  \label{fig:results-itmd-away-side}
\end{figure}

Figure~\ref{fig:results-itmd-away-side} compares the matched result in the back-to-back region with a calculation in the improved transverse-momentum-dependent (iTMD) factorization framework~\cite{Kotko:2015ura,vanHameren:2016kkz,vanHameren:2023oiq}, supplemented by the Sudakov resummation of soft-gluon radiation~\cite{Mueller:2012uf,Mueller:2013wwa}, as in Ref.~\cite{Caucal:2025zkl}. The iTMD calculation uses gluon distributions constructed from the same dipole as in this work, applies the same hadron cuts, retains only the quark-initiated $qg$ channel, and uses the JAM24 charged-hadron fragmentation functions~\cite{Anderson:2024evk}.

Two adjustments make the comparison meaningful. First, the matched Monte Carlo results contain, in addition to the correlated back-to-back pairs, uncorrelated pairs that produce a $\Delta\phi$-independent pedestal, for instance from the DPS contribution of Eq.~\eqref{eq:DPS} and from independent shower emissions. The iTMD calculation does not include this pedestal. For each value of $Q_0^2$, we therefore subtract from the matched Monte Carlo result a constant pedestal, taken as the minimum of the full azimuthal histogram. Second, the two calculations differ in their absolute normalization, which is mostly affected by the uncertainties of the fragmentation functions~\cite{Caucal:2025zkl}. We therefore multiply the iTMD curves for both values of $Q_0^2$ by a common factor of $2.5$, so that the comparison concerns the shape of the away-side peak and its relative suppression.

Both calculations show a clear suppression of the away-side peak from $p+p$ to $p+\mathrm{Pb}$. In the bin centered at $\Delta\phi=\pi$, the pedestal-subtracted matched values for $Q_0^2=1$ and $3.2\,\mathrm{GeV}^2$ are close to the rescaled iTMD values. Since the rescaling is common to both targets, the more meaningful comparison is the $p+\mathrm{Pb}$ to $p+p$ ratio in this bin, which is $0.73\pm0.07$ for the matched calculation and $0.80$ for iTMD; the two results are consistent within the uncertainty. The matched Monte Carlo away-side peak is also slightly narrower than the iTMD curves. These differences may reflect the different treatments of radiation. The matched calculation includes the exact $\mathcal O(\alpha_s)$ real emission at general kinematics and a parton shower with energy--momentum conservation. The iTMD calculation instead relies on the back-to-back limit, with the one-loop perturbative Sudakov factor, a nonperturbative Sudakov factor, and collinear fragmentation functions.

\section{Conclusion}
\label{sec:conclusion}
We have taken a first step toward an NLO event generator for forward particle production in proton--proton and proton--nucleus collisions in the hybrid CGC formalism. In this work, we have matched the NLO calculation in the projectile-quark channel, which comprises the Born and virtual contributions and the real $q\to qg$ emission, to a parton shower. To our knowledge, this is the first NLO calculation in the CGC framework matched to a realistic Monte Carlo parton shower. We subtract the initial-state and final-state collinear singularities locally and absorb the rapidity divergence into BK evolution, so that the one- and two-parton contributions are separately finite. The target correlators of the pair are evaluated at the momentum fraction fixed by both outgoing partons, so that the pair has the same weight whichever parton is observed. The one-parton contribution then absorbs the resulting change in the projected pair yield, which preserves the NLO single-inclusive spectrum. These contributions are matched to the space-like and time-like showers of \textsc{Pythia}~8 following the MC@NLO method, so that the expansion of the matched result through $\mathcal O(\alpha_s)$ reproduces the fixed-order NLO result without double counting. Radiation from the target side is generated by a backward parton-branching shower built on the dipole gluon distribution, and the events are hadronized with the Lund string model.

One of the central outcomes of the matching is that the single-inclusive spectrum remains positive. Fixed-order NLO calculations in the hybrid formalism can yield negative cross sections at large transverse momentum, because large double and single logarithms are truncated at $\mathcal O(\alpha_s)$. In our matched calculation, these Sudakov logarithms are resummed by the parton shower down to its cutoffs. In section~\ref{subsec:mc-counterterms}, we showed that the first-order expansion of the parton shower reproduces the double and single logarithms isolated from the one-quark coefficient, so that these logarithms are exponentiated by the shower rather than truncated. The matched charged-hadron spectrum in the quark channel remains positive throughout the transverse-momentum range studied.

In the projectile-quark channel, the generator reproduces the NLO single-inclusive parton spectrum, so that, after showering and hadronization, single-inclusive hadron spectra are obtained at NLO plus parton-shower accuracy. The same events yield dihadron correlations at leading order with parton-shower corrections, with the experimental kinematic constrains applied event by event to both observables. The real $qg$ contribution, including the non-factorizable part of the four-point correlator, is evaluated at general two-parton kinematics beyond the back-to-back approximation, so that the dihadron correlation is predicted for all azimuthal separations, including the pedestal from double-parton scattering. Since complete hadronic final states are generated, jet observables can be obtained from the same events.

In a first numerical study at $\sqrt{s_{NN}}=5.36$~TeV, using a dipole ansatz with a power-law tail, we find that the away-side peak of the forward dihadron correlation is generated almost entirely by the resolved $qg$ events. When $Q_0^2$ increases from $1\,\mathrm{GeV}^2$ for the proton to $3.2\,\mathrm{GeV}^2$ for lead, the pair yield per trigger in the bin centered at $\Delta\phi=\pi$ is suppressed by an amount comparable to that found in an iTMD calculation with Sudakov resummation, in the same channel and with the same hadron kinematic regions. Since the present result covers only the projectile-quark channel, it is not yet a complete prediction to be compared with data.

Completing the event generator requires several extensions. First, the matching will be extended to all partonic channels, in particular the gluon-initiated channels $g\to gg$ and $g\to q\bar q$. Second, the dipole ansatz will be replaced by the proton and lead dipole amplitudes extracted in our previous global analyses with physics-informed neural networks~\cite{Dai:2026nzp,Dai:2026rgl}, which will be used consistently in the hard scattering and in the target-side shower. With these ingredients, the complete generator will allow a simultaneous, quantitative comparison with measurements at RHIC and the LHC, including those expected from ALICE FoCal, of forward single-inclusive hadron and jet spectra and of dihadron and dijet correlations. Since the events contain complete hadronic final states, the framework can also be applied to other observables sensitive to saturation, such as energy--energy correlators in the forward region.

\acknowledgments
We thank  Heikki M\"antysaari, Farid Salazar,  Bj\"orn Schenke, Bo-Wen Xiao and Lei Wang for helpful discussions. This work was supported in part by the NSFC under grant No. 12647106.  H. D is partially supported by NSFC under Grant No. 12535010. S.Y.W. is supported by National Science Foundation of China under Grant No. 12405156. C. Y is supported in part by National Natural Science Foundation of China (NSFC) under Grant No. 12547164 and the China Postdoctoral Science Foundation under Grant Number 2025M783388. 

\bibliographystyle{JHEP}
\bibliography{refs}

\end{document}